\documentclass[%
 reprint,
 amsmath,amssymb,
 aps,
]{revtex4-2}

\usepackage{physics}
\usepackage{graphicx}
\usepackage{dcolumn}
\usepackage{bm}
\usepackage{float}
\usepackage[colorlinks=true, allcolors=blue]{hyperref}

\begin{document}

\preprint{APS/123-QED}

\title{Orientation-Resolved Quantum Magnetometry with Spin Defects in Two-Dimensional Materials}

\author{Robert Kramer}
\affiliation{
Department of Physics, Worcester Polytechnic Institute, Worcester, Massachusetts 01609, USA 
}
\author{Sathwik Bharadwaj}
\email{sdaralagodudatta@wpi.edu}
\affiliation{
Department of Physics, Worcester Polytechnic Institute, Worcester, Massachusetts 01609, USA 
}

\date{December 8, 2026}

\begin{abstract}
Orientation-resolved quantum magnetometry with spin defects often relies on multiple crystallographic defect orientations to reconstruct the field vector, leading to spectral complexity, reconstruction uncertainty, and limited scalability. Here, we show that the rhombicity of spin defects in two-dimensional materials circumvents this requirement and enables a fundamentally distinct approach. We develop a general theoretical framework for quantum magnetometry with rhombic spin defects and demonstrate strongly enhanced orientation-dependent frequency shifts. We further show that rhombicity uniquely determines the optimal bias-field regime for maximizing orientation sensitivity. To quantify joint angular resolution, we introduce a correlated resolution metric and demonstrate high sensitivity over the full $4\pi$ solid angle and across a wide range of magnetic fields. Our results establish highly rhombic spin defects in two-dimensional materials as a promising platform for nanoscale orientation-resolved quantum magnetometry.
\end{abstract}

\maketitle

\section{\label{sec:level1}Introduction}

Quantum sensing with optically addressable spin defects in solid-state systems has emerged as a powerful platform for magnetic field sensing \cite{xue2026magnon, le2025wideband, rovny2025multi, rovny2024nanoscale, marcks2024quantum,  alsid2023solid}. With spin defects, one can achieve high-sensitivity, non-invasive detection, and room-temperature operation. Increasingly, applications such as geomagnetic navigation \cite{yu2025experimental, glenn2017micrometer}, biomedical imaging \cite{aslam2023quantum, ishiwata2026molecular, omar2026human}, and imaging topological spin textures \cite{curtis2024probing, fratian2026altermagnetic, healey2026omnidirectional} require the determination of both the magnitude and angular orientation of magnetic fields. Consequently, orientation-resolved quantum magnetometry represents a major frontier in quantum sensing.

Spin defects in bulk materials, such as the nitrogen-vacancy (NV$^-$) center in diamond and the divacancy center in silicon carbide (4H-SiC), represent some of the most mature platforms for quantum magnetometry \cite{barry2020sensitivity, PhysRevB.101.064102, zhao2026optically, stuermer2026quantum}. Recent advances in Hamiltonian-based vector reconstruction \cite{lonard2026limits}, isotropic magnetic flux concentration \cite{bwm1-hw59}, and cavity-enhanced microwave readout \cite{wd4d-qf28} have improved angular accuracy, dynamic range, and full $4\pi$-steradian sensing capabilities. However, these approaches rely on measurements from multiple crystallographic defect orientations \cite{lonard2026limits}, corresponding to multiple spin quantization axes. This requirement increases spectral complexity and introduces sensitivity to strain, temperature variations, and uncertainty in spin-Hamiltonian parameters. Hence, achieving orientation-resolved quantum magnetometry without the aid of multiple defect orientations remains a significant challenge.

Here, we establish rhombicity as the key design parameter governing orientation-resolved quantum magnetometry, quantified by the ratio of transverse $(E)$ and axial $(D)$ zero-field splitting (ZFS). In low-rhombicity spin defects such as NV$^-$ and 4H-SiC ($|E/D| \approx 0$), the spin spectrum depends predominantly on the magnetic-field projection along the defect axis. In contrast, we show that highly rhombic spin defects enable high-fidelity encoding of both azimuthal ($\phi$) and polar ($\theta$) angles directly in the optical spectrum without need for multiple crystallographic orientations.

In this regard, spin defects in two-dimensional (2D) materials provide a promising platform for orientation-resolved quantum magnetometry. In 2D van der Waals materials, reduced local symmetry and anisotropic crystal fields result in enhanced rhombicity. The atomically thin host 2D lattice simultaneously provides a crystallographic reference frame and enables quantum sensing in extremely close proximity of magnetic sources. These attributes open up opportunities for orientation-resolved quantum magnetometry from a single defect. 

In this Letter, we develop a general theory of orientation-resolved magnetometry for rhombic spin defects. We consider hexagonal boron nitride (hBN) as a prototype 2D material for our calculations, as it hosts two promising spin defects with exceptional rhombicity: the boron vacancy center ($\rm V_B^-$) \cite{biswas2025quantum,dikshit2026quantum, solanki2026subterahertz, vogl2026defects}, and the carbon-related defect (hBN-C) \cite{Mendelson2021, Stern2022, stern2024quantum, M.Gilardoni2025, PhysRevB.111.195404}. By solving the Lindblad master equation \cite{shnaiderov2026optimal, patel2024room, wang2026exponential, PhysRevB.108.085203, sun2023limits, sun2024computational}, we calculate the optically detected magnetic resonance (ODMR) spectrum over a broad range of magnetic field strengths and orientations. We show that especially hBN-C exhibits well-resolved spin resonances even in the absence of an external magnetic field. Further, we demonstrate that the rhombicity of the spin defect directly determines the optimal crossover bias-field regime for maximizing orientation sensitivity. We establish this by deriving the Fisher Information (FI) and corresponding Cramér-Rao bounds (CRBs) over the entire $4\pi$-steradian orientation. To quantify orientation-resolved quantum magnetometry, we introduce a correlated resolution metric and demonstrate high orientation sensitivity over fields ranging from a few to hundreds of millitesla. Our results establish spin defects in 2D materials with high rhombicity as promising platforms for nanoscale orientation-resolved quantum magnetometry.

\begin{figure*}[t]
\includegraphics[width=1\linewidth]{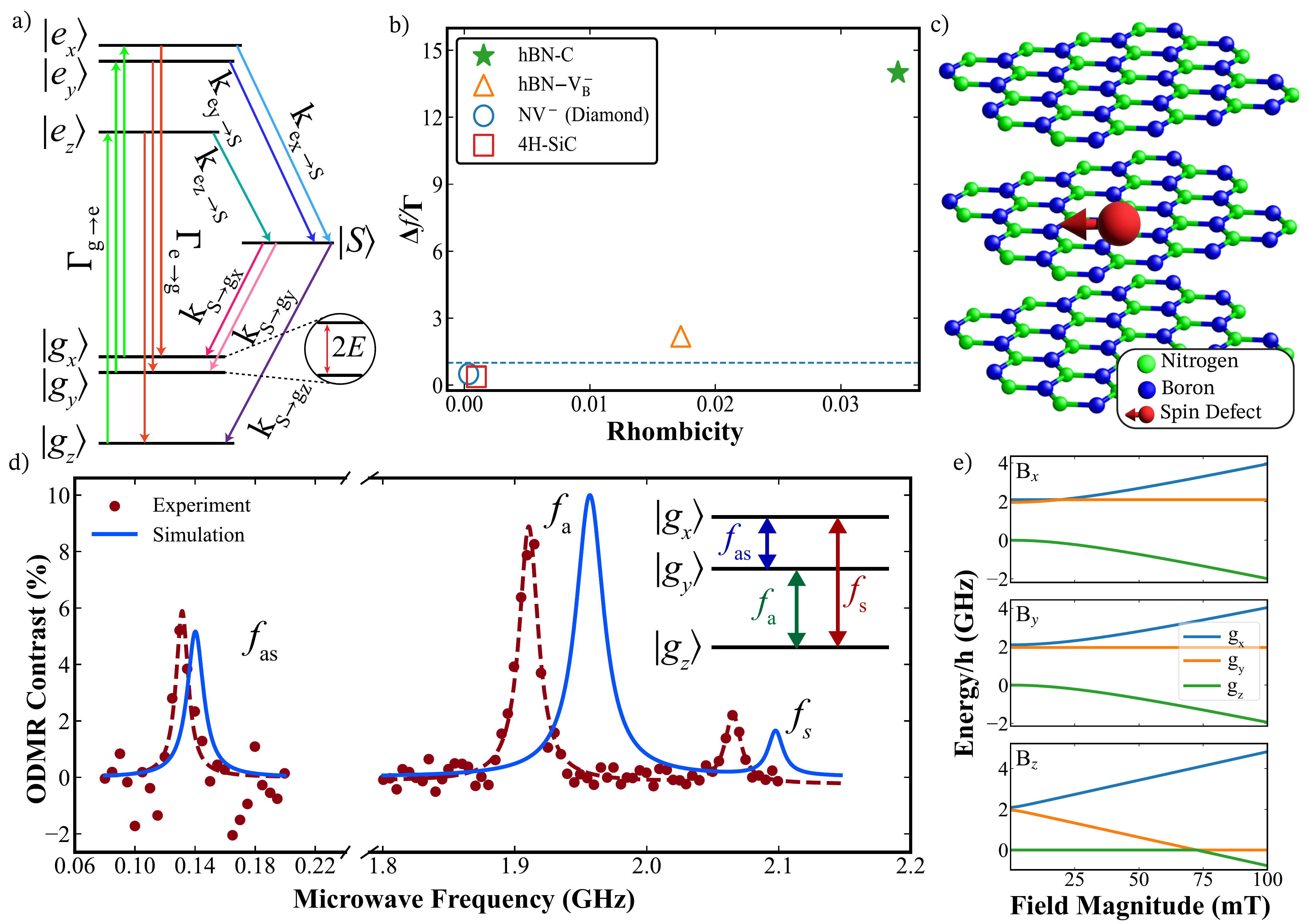}
\caption{\label{fig:fig1}(a) Energy diagram for the rhombic spin defect with spin $S=1$. The spin-1 ground ($\ket{g_i}$) and excited ($\ket{e_i}$) states are coupled via optical transition (green and orange arrows). Intersystem crossings (blue and purple arrows) couple the spin-1 states to an intermediate spin-0 singlet state ($\ket{S}$). At zero field, the $\ket{g_x}$ and $\ket{g_y}$ states are separated by $2E$, as depicted in the inset. (b) Resolvability of ODMR peaks at zero magnetic field for various known defects, plotted as a function of rhombicity $(|E/D|)$. See supplementary material for the parameters used in this figure. (c) Schematic representation of a spin defect in 2D hBN. The arrow denotes the quantization axis, which is in the plane of the lattice. (d) ODMR contrast as a function of the microwave frequency at zero magnetic field for hBN-C. We observe that our calculation reproduces all three experimentally observed resonant transitions. Experimental data points were extracted from Ref. \cite{M.Gilardoni2025}. The inset shows the frequency splitting of ground states at zero-field. (e) Ground state energies as a function of an external magnetic field along the three principal axes for hBN-C.}
\end{figure*}
\section{Theory of Orientation-Resolved Quantum Magnetometry}
The Hamiltonian for the ground states of a spin-1 defect is given by
\begin{equation} \label{Hamiltonian}
    H = D\hat{S}_z^2 + E(\hat{S}_x^2-\hat{S}_y^2) + \gamma \mathbf{B}\cdot\mathbf{S}.
\end{equation}
where $\gamma$ is the electron gyromagnetic ratio and $\mathbf{S} = \{S_x,S_y,S_z\}$ are the spin-$1$ matrices.  
We consider the hBN layer along the $yz$ plane and the main axis of the spin defect to be in the plane (Fig.~\ref{fig:fig1}c). 

We consider the electronic energy-level configuration with three ground-states and three optically excited-states, with an intermediate metastable state. Population transfer from the excited-states to the ground-states can occur via radiative or non-radiative decays. Non-radiative decays involve successive forward and reverse intersystem crossing. When $E\neq 0$, we obtain three non-degenerate ground and excited states even in the absence of an external magnetic field. Transitions between ground-state sub-levels can be driven resonantly, resulting in three observable spin resonances, denoted as $f_a, f_s, f_{as}$. Here, $f_a$ represents the transition between the lowest $\left|g_z\right> = \left|m_s = 0\right>$ to the antisymmetric $\left|g_y\right> = \left(\left|m_s = 1\right>-\left|m_s = -1\right>\right)/\sqrt{2}$ state, $f_s$ represents the transition between $\left|g_z\right>$ to the symmetric $\left|g_x\right> = \left(\left|m_s = 1\right>+\left|m_s = -1\right>\right)/\sqrt{2}$ state, and $f_{as}$ is the transition between $\left|g_y\right>$ and $\left|g_x\right>$. We note that this is distinct from the case of $E/D \approx 0$, where the ground state for the zero-field spin Hamiltonian has a singlet $\left|m_s = 0\right>$ and degenerate $\left|m_s = \pm 1\right>$ states where a magnetic field along the quantization axis splits the degeneracy. In general, the non-radiative transition rates associated with each excited and ground-states are distinct from each other, as illustrated in Fig.~\ref{fig:fig1}(a). In Fig.~\ref{fig:fig1}(e), as an example, we plot the eigenenergies of the Hamiltonian as a function of $B_x, B_y,$ and $B_z$ for hBN-C.

To compute the ODMR spectrum, we solve the Lindblad master equation for a seven-dimensional density matrix $\rho$, given by
\begin{equation} \label{Lindblad}
    \frac{d\rho}{d t} = \frac{-i}{\hbar}[H',\rho] + \sum_j \left(L_j\rho L_j^\dagger - \frac{1}{2}\{L_j^\dagger L_j,\rho\}\right).
\end{equation}
where, $H' = H + H_{MW}$, with $H_{MW} = \gamma\sin(\Omega_{MW}t)\mathbf{B}_{MW}\cdot\mathbf{S}$, $\mathbf{B}_{MW} \propto \langle 1,1,1 \rangle$ and $\Omega_{MW}$ is the microwave frequency. In the above equation, the first term describes the unitary evolution, and the second term describes the non-unitary evolution. In the second term, the Lindbladian jump operators $L_j = \sqrt{\gamma_j}\ketbra{f}{i}$, where $\ket{i}$ and $\ket{f}$ represent the initial and final states, and $\gamma_j$ is the damping rate. For example, the jump operator for the direct optical excitation is given by $\sqrt{\Gamma_{g \to e}} \sum_{j=x,y,z} \ketbra{e_j}{g_j}$. All damping rates employed in our simulations were systematically optimized to reproduce the experimentally observed ODMR spectrum (see supplementary material for further information).

To evaluate photoluminescence (PL) contrast, we compute the percentage change in  $\text{PL} =  \Gamma_{e\to g}\sum_{j=x,y,z}\ketbra{e_j}{e_j}$ between steady states of $\rho$ with and without microwave. In Fig.~\ref{fig:fig1}(d) we plot the ODMR spectrum at zero applied magnetic field for hBN-C. We observe that our calculations closely match experimentally observed resonance frequencies and linewidths \cite{M.Gilardoni2025}. This strong agreement validates the underlying electronic-level model considered here and provides the foundation for extending the analysis to arbitrary fields. 

We note that all three resonant transitions in the ODMR spectrum for hBN-C are well resolved. This is in direct contrast with NV$^-$ in diamond and divacancy in 4H-SiC. To quantify this, we define the spectral resolvability as the ratio of difference in resonance frequencies and linewidth ($\Delta f/\Gamma$ = $(f_s-f_a)/\Gamma$). In Fig.~\ref{fig:fig1}(b), we plot $\Delta f/\Gamma$ at zero magnetic field as a function of rhombicity for several spin defect candidates. We observe that hBN-C exhibits the highest spectral resolvability, highlighting the ability to distinguish all spin resonances and significantly reducing the spectral congestion. This exceptional spectral resolvability makes rhombic spin defects such as hBN-C a promising candidate for orientation-resolved quantum magnetometry.

To demonstrate this, we compute the dependence of $f_{as}$, $f_{a}$, and $f_{s}$ with respect to $B$, $\theta$, and $\phi$. We diagonalize Eq.~(\ref{Hamiltonian}) for arbitrary $\mathbf{B}$ and compute the difference between the eigen-energies and obtain (supplementary material) the analytical expressions:
\begin{eqnarray}
\nonumber 
    f_{as}(B,\theta,\phi) &=& \frac{2\sqrt{K}}{\sqrt3}\sin\frac{\alpha}{3}; \\ \nonumber
f_a(B,\theta,\phi) &=& \sqrt{K}\Bigg[\cos\frac{\alpha}{3} - \frac{1}{\sqrt3}\sin\frac{\alpha}{3}\Bigg]; \\ \label{f_ABC}
f_s(B,\theta,\phi) &=& \sqrt{K}\Bigg[\cos \frac{\alpha}{3} + \frac{1}{\sqrt3}\sin\frac{\alpha}{3}\Bigg],
\end{eqnarray}
where $\alpha = \cos^{-1} (J/2K^{3/2})$,
\begin{eqnarray}  \label{K}
    K &=& D^2 + 3E^2 + 3\gamma^2 B^2,  \nonumber\\
    J &=& 2D^3 - 18DE^2 - 27\gamma^2 B^2 D \label{J} \\  &\times& \Biggl[\left(\cos^2\theta - \frac{1}{3}\right)  - \left(\frac{E}{D}\sin^2\theta \cos2\phi\right)\Biggr]. \nonumber
\end{eqnarray}

We note that the dependence of $f_{as}, f_a$, and $f_s$ on $\phi$ is given by the last term in Eq.~(\ref{J}), which is directly proportional to rhombicity $(|E/D|)$. The azimuthal sensitivity vanishes in the axial-symmetry limit $E/D \rightarrow 0$. The rhombicity breaks axial symmetry around the defect axis, allowing $\phi$ rotations to modify the eigenstate mixing and therefore the transition frequencies. In NV$^-$, $E \approx 1\,$MHz ($E \ll D$), limiting the sensitivity of single NV$^-$ defects with respect to $\phi$. However, in hBN-C, $E = -70\,$MHz, resulting in a significantly enhanced sensitivity for $\phi$.

\begin{figure}[t]
\includegraphics[width=1\linewidth]{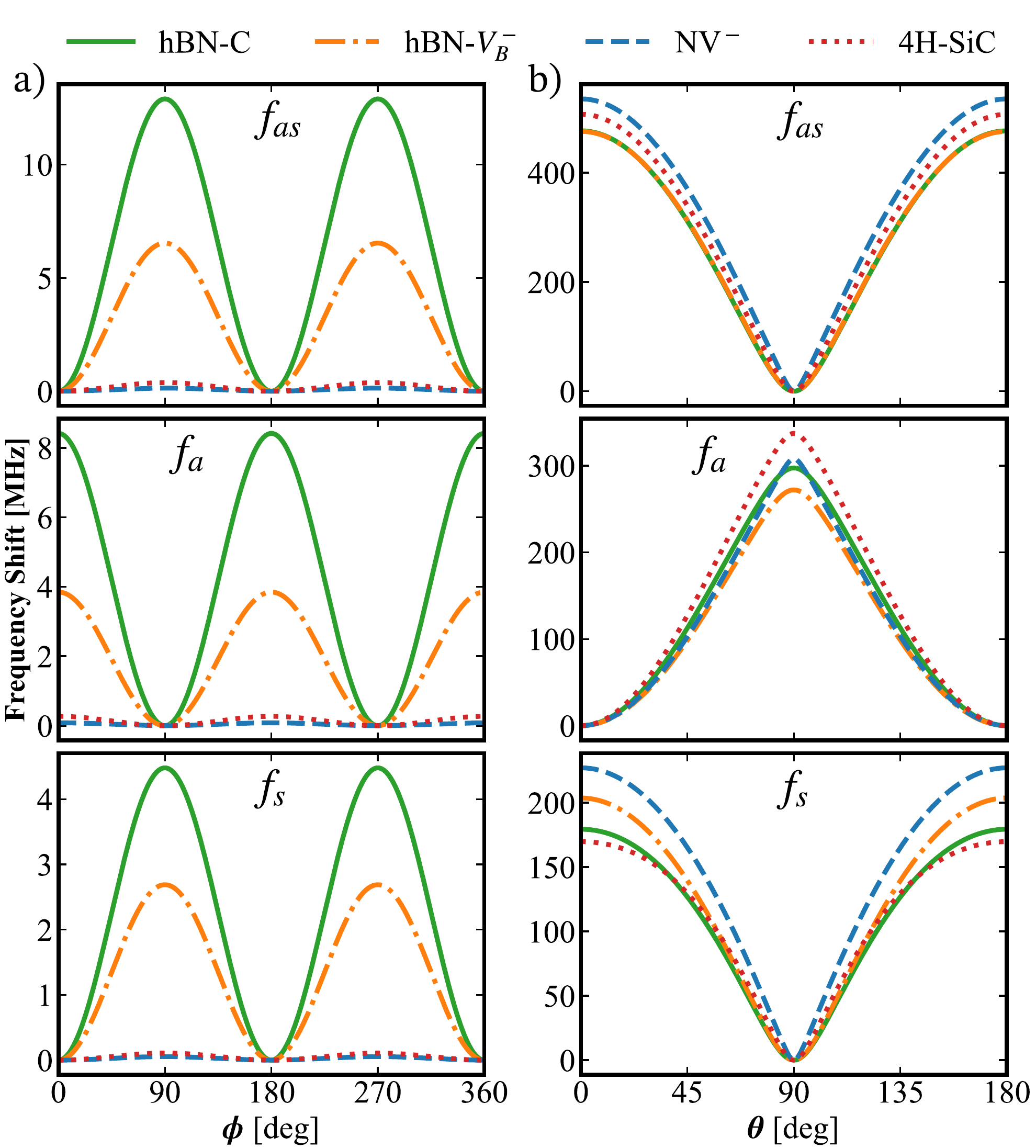}
\caption{\label{fig:fig2} Resonant frequency shifts are plotted with respect to angular coordinates $\phi$ (a) and $\theta$ (b) for a 10 mT B-field computed for NV$^-$, divacancy in 4H-SiC, $\rm{V_B^-}$, and hBN-C. $\theta = \pi/2$ for (a) and $\phi = \pi/4$ for (b).}
\end{figure}

In Fig.~\ref{fig:fig2}, we plot resonant frequency shifts as a function of $\phi$ and $\theta$ for a 10 mT magnetic field, compared for various defects. We observe that hBN-C displays frequency shifts with $\phi$-rotation nearly 20 times larger than that of NV$^-$, whereas all defects considered here exhibit nearly identical dependency with $\theta$ for all resonant transitions. Hence, rhombicity emerges as a key parameter for achieving full orientation resolvability.

\section{Optimal Bias Field Set by Rhombicity}
For spin defects in bulk materials, typically, a bias field is applied perpendicular to the quantization axis to increase sensitivity to off-axis magnetic fields \cite{beaver2024optimizing}. The bias field can significantly enhance the orientation dependence of spin-transition frequencies. Here, we show that the rhombicity determines the optimal bias field regime to maximize the orientation sensitivity. 

To isolate the orientation dependence of the spin-transition frequencies, we computed the normalized angular gradients, $\Gamma_{\theta,a,s}=B^{-1}\partial f_{a,s}/\partial\theta$ and $\Gamma_{\phi,a,s}=(B\sin\theta)^{-1}\partial f_{a,s}/\partial\phi$. These angular gradients represent the frequency variation per unit angular displacement of the magnetic-field vector and therefore quantify the angular anisotropy of the spin spectrum. Our objective is to identify the bias-field regime that maximizes the angular gradients and thereby enhances the orientation resolvability. We define $B_D=D/\gamma$ and $B_E=E/\gamma$ as the axial and rhombic magnetic field. In hBN-C, $B_D = 72.34$ mT and $B_E = 2.5$ mT. 

In the low-field limit, $B\ll B_E$, we can analytically show that $\Gamma_{\theta,a,s}$ and $\Gamma_{\phi,a,s}$ vanish (supplementary material), reflecting the weak orientation dependence of the spin defect. In contrast, in the limit $B\gg B_D$, $\Gamma_{\theta,a,s}$ and $\Gamma_{\phi,a,s}$ approach asymptotically small values. We find that the angular gradients attain their maxima in the crossover-field regime, $B_E<B_{\rm bias}<B_D$ (see Fig.~S2 in the Supplementary Information), where the interplay between the Zeeman and rhombicity interactions results in the largest angular variation of the spin-transition frequencies. Accordingly, in our subsequent calculations, we choose $B_{\rm bias}=25~\mathrm{mT}$, and the bias-field orientation $(\theta_{\rm bias},\phi_{\rm bias})$ is selected to simultaneously maximize $\Gamma_{\theta,a,s}$ and $\Gamma_{\phi,a,s}$. 

We note that the orientation sensitivity is optimal only when Zeeman and rhombic interactions are comparable. If the Zeeman interaction is much smaller than $B_E$, intrinsic splitting dominates and the spectrum is less sensitive to field orientation. If the Zeeman interaction is much larger than $B_D$, the quantization axis aligns with the external field and the angular anisotropy is suppressed. Therefore, maximum orientation sensitivity occurs in the crossover regime $B_E<B_{\rm bias}<B_D$. 

\section{Cram\'er-Rao Bounds for Orientation Estimation}

\begin{figure}
\includegraphics[width=1\linewidth]{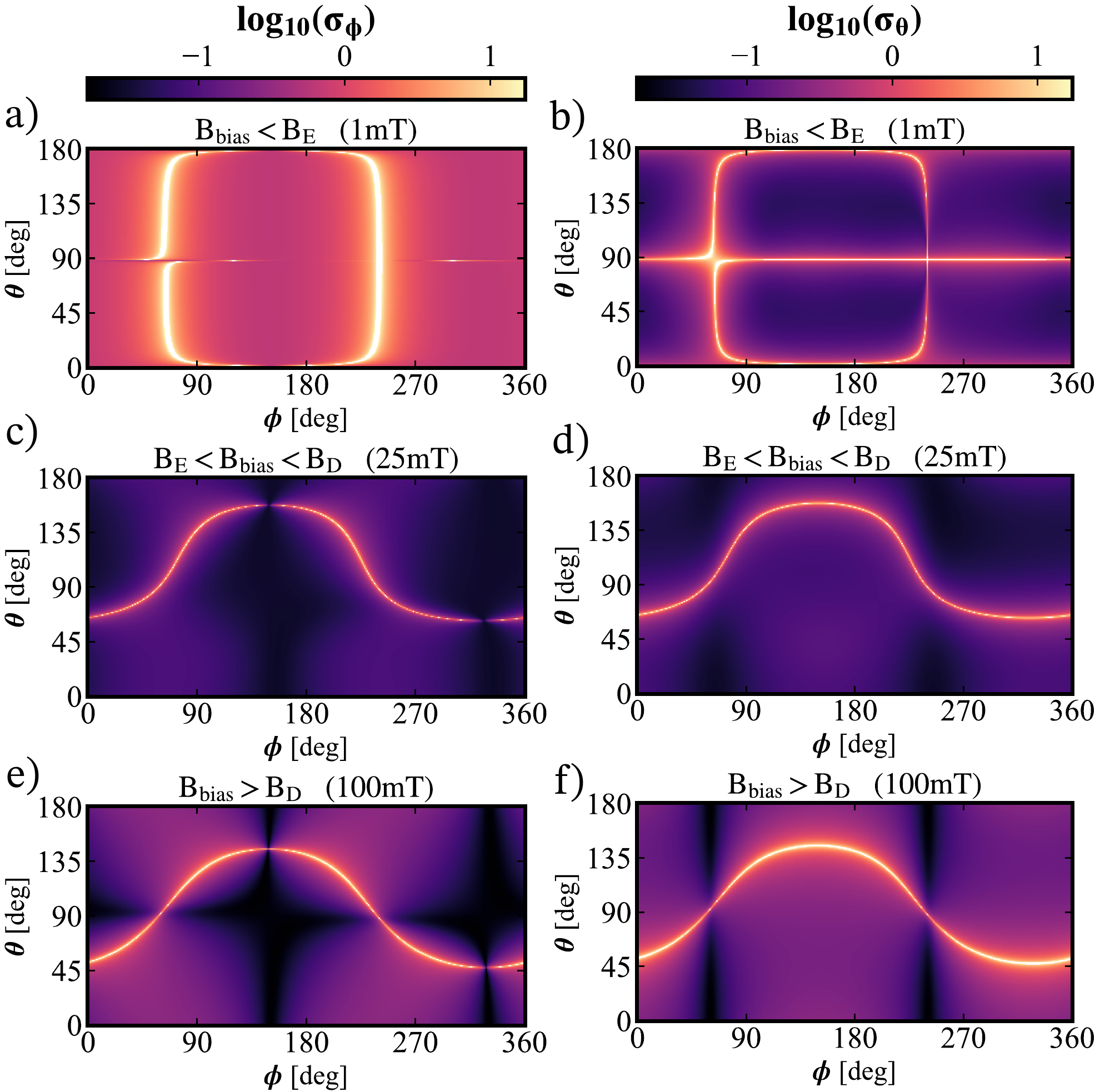}
\caption{\label{fig:fig3} Cramér-Rao Bounds (CRBs) for (a,c,e) azimuthal $(\phi)$ and (b,d,f) polar $(\theta)$ angles of an external magnetic field of magnitude $1\,$mT. Here, we consider the bias fields with orientation $\theta_\mathrm{bias} = 92^\circ$ and $\phi_\mathrm{bias} = 60^\circ$, each row here corresponds to a bias field of magnitude $1\,$mT, $25\,$mT, or $100\,$mT. For hBN-C, B$_E = 2.50$ mT, B$_D = 72.34\,$ mT.}
\end{figure}

To obtain a quantitative estimate for the sensitivity of orientation-resolved quantum magnetometry, we derive the FI Matrix and CRBs of all angular components (supplementary material). We assume continuous-wave ODMR operating in the shot-noise-limited regime, where the detected photon counts obey Poisson statistics. Each ODMR resonance is described by a Lorentzian lineshape characterized by its peak contrast $C_k$ and full-width-at-half-maximum $\Delta f_k$. We derive an analytical expression for FI matrix, given by
\begin{equation} \label{CFIM}
        \mathcal{I}_{ij} =  \frac{27}{16} \sum_{k={as},a,s} \frac{1}{R(1+\frac{3}{4}C_k)} \left(\frac{RC_k}{\Delta f_k}\right)^2 \frac{\partial f_k}{\partial B_i} \frac{\partial f_k}{\partial B_j},  
\end{equation}
where $R$ is the photoluminescence in the absence of a microwave, and ${\partial f_k}/{\partial B_i}$ quantifies the intrinsic spectral response of the spin defect to magnetic-field variations. Hence, enhanced orientation sensitivity originates from both high ODMR contrast and large angular frequency gradients. Further, the CRBs of $\theta$ and $\phi$ are given by
\begin{equation} \label{theta_phi_sens}
    \sigma_\phi \ge \sqrt{[\mathcal{I}^{-1}]_{\phi\phi}}, \quad
    \sigma_\theta \ge \sqrt{[\mathcal{I}^{-1}]_{\theta\theta}}.
\end{equation}
In Fig.~\ref{fig:fig3}, we plot $\sigma_\phi$ and $\sigma_\theta$ as a function of $\phi$ and $\theta$ in three distinct bias-field regimes. We find that the minimum CRBs for both $\phi$ and $\theta$ occur in the same crossover-field regime $B_E<B_{\rm bias}<B_D$, identified earlier, demonstrating that the optimal bias field emerges directly from the maximization of the angular frequency gradients. 

\section{Correlated Resolution Metric for Orientation-resolved Sensing}
The individual CRBs associated with $\phi$ and $\theta$ do not provide a complete measure of orientation sensitivity. In particular, CRBs exhibit deadzones, defined as regions in the orientation space where the sensitivity to one or both angular coordinates is strongly suppressed, resulting in large estimation uncertainties. Orientation-resolved sensing requires simultaneous estimation of both angles, including their correlations. The current literature lacks a rigorous quantitative framework for the correlated resolution metric. Here, we resolve this by defining a correlated resolution metric $(\zeta)$ that provides a unified measure of orientational resolvability and enables a direct identification of deadzones. 

\begin{figure}
\includegraphics[width=1\linewidth]{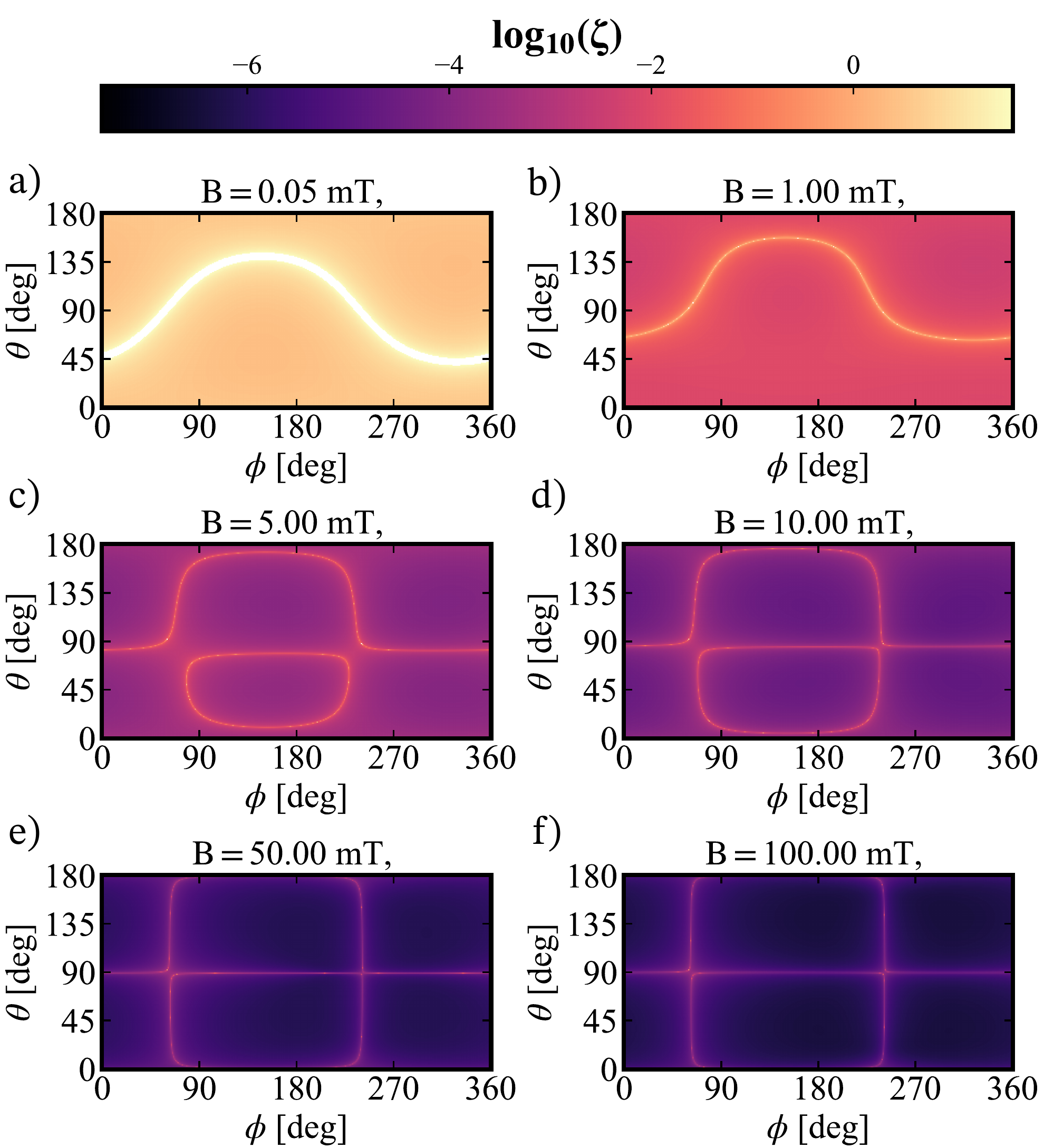}
\caption{\label{fig:fig4} Correlated Resolution Metric $\zeta$ is plotted as a function of all possible external field orientations ($\theta,\phi$) for a 25 mT bias field applied at $\theta_\mathrm{bias} = 92^\circ$ and $\phi_\mathrm{bias} = 60^\circ$. Here, we consider magnetic field values ranging from 0.05 mT to 100 mT.}
\end{figure}

We are interested in the estimation of 2D vector $\bm x = (\theta,\phi)$. We consider an unbiased estimator with the expectation of $\bm x$ as the ground truth $\left(\langle \bm x \rangle = (\overline{\theta},\overline{\phi})\right)$, and a set of random Euclidean distances between the measured outcomes and their ground truth as $\delta \bm{x} = \bm{x} - \langle \bm x \rangle = (\delta\theta,\delta\phi)$. The covariance matrix of $\delta\bm x$ is given by $\Sigma = \mathcal{I}^{-1}$. The eigenvalues of the symmetric matrix $\Sigma$ form the basis for the Mahalanobis ellipse, and we define $\zeta(\theta,\phi)$ as the area of the Mahalanobis ellipse \cite{DEMAESSCHALCK20001}, given by
\begin{equation}
        \zeta = \pi\sqrt{\det\!\left(\Sigma \right)}.
\end{equation}
We note that $\zeta(\theta,\phi)$ quantifies the uncertainty of the joint estimation of $\theta$ and $\phi$, including their correlations. In Fig.~\ref{fig:fig4}, we plot $\zeta$ as a function of $\theta$ and $\phi$ for measuring magnetic-field magnitudes ranging from $50\,\mu\mathrm{T}$ to $100\,\mathrm{mT}$, with bias field $B_{\rm bias} = 25$ mT. The intrinsic rhombicity of hBN-C suppresses orientation deadzones, yielding finite orientational resolvability even in the low-field regime. With increasing magnetic-field strength, the deadzones are progressively reduced, leading to uniformly low values of $\zeta$ across orientation space. Our results establish rhombic spin defects in hBN as a promising platform for orientation-resolved quantum magnetometry, providing robust resolvability for fields ranging from few milliteslas to well beyond $100\,\mathrm{mT}$.

\section{Discussions and Outlook}
High ODMR contrast is often emphasized as the primary figure of merit for defect-based quantum magnetometers. However, our results establish rhombicity as the most fundamental spin-Hamiltonian parameter for orientation-resolved quantum magnetometry. We have shown that highly rhombic $S=1$ spin defects in 2D materials can intrinsically encode complete field orientation information, eliminating the need for multiple defect orientations employed in conventional bulk spin defects. We further establish the crossover bias field regime, $B_E < B_{\rm bias} < B_D$, where the angular gradients, FI, and the correlated resolution metric are simultaneously enhanced. Together, these findings define the design and operating space for high-fidelity magnetic-field orientation readout using spin defects.   

Further, the high rhombicity simultaneously enhances the orientation sensitivity of resonance frequency shifts and reduces spectral complexity by lifting degeneracies and increasing resonance separation. This advantage is particularly important at low magnetic fields, where current approaches often suffer from resonance overlap and inhomogeneous broadening. In this regard rhombic spin defects in 2D materials, such as $\rm{hBN-C}$ are particularly promising for geomagnetic sensing, quantum navigation, and nanoscale magnetic-field imaging.

More broadly, our work establishes a framework for evaluating future spin defect systems for orientation-resolved quantum magnetometry. The axial and transverse ZFS can be extracted experimentally through electron spin resonance (ESR) \cite{li2022identification, clua2023isotopic, murzakhanov2021creation} or ODMR spectroscopy \cite{mathur2022excited,  konrad2026intermediate}, and computationally with spin-polarized density functional theory (DFT) calculations \cite{ivady2020ab,PhysRevB.110.184302,7xrx-2fd2}. The correlated resolution metric introduced in our work directly connects these spin-Hamiltonian parameters to quantify orientation-resolvability. Unlike conventional sensitivity measures based on independent parameter uncertainties, the correlated resolution metric captures the joint uncertainty of the field orientation. Hence, enabling systematic comparisons across defect platforms and providing a universal figure of merit for optimizing the orientation-resolved quantum magnetometry. 

\section*{Acknowledgments}
We would like to thank Worcester Polytechnic Institute for supporting this work. 
\section*{Data Availability}
There are no publicly available research data or software supporting this manuscript. Requests
for further information or data should be sent to the authors.
\bibliography{biblio}

\newpage

\onecolumngrid

\clearpage

\setcounter{figure}{0}
\setcounter{section}{0}
\setcounter{equation}{0}
\renewcommand{\thesection}{\Roman{section}}
\renewcommand{\theequation}{S\arabic{equation}}
\renewcommand{\thefigure}{S\arabic{figure}}
\renewcommand{\thetable}{S\arabic{table}}

\begin{center}
    {\large \textbf{Supplementary Info: Orientation-Resolved Quantum Magnetometry with Spin Defects in Two-Dimensional Materials}} \\[1em]
    Robert Kramer, Sathwik Bharadwaj \\
    \textit{\small Department of Physics, Worcester Polytechnic Institute, Worcester, Massachusetts 01609, USA}
\end{center}

\section{Magnetic Field Orientation Dependence of Rhombic Spin Defects}
To achieve complete orientation-resolved quantum magnetometry, we require the reconstruction of the magnetic field components  ($B, \theta, \phi$) as a function of the resonant frequencies $f_{as}, f_a,$ and $f_s$ observed in the ODMR spectrum. In this section, we derive forward and inverse relationships to establish the dependence of $f_{as}, f_a,$ and $f_s$ on $B, \theta, \phi$ and rhombicity $\left|E/D\right|$. Further, we compute the limits of the resonant frequencies for both the low-field $B\ll B_E$ and high-field $B\gg B_D$ regimes, where $B_E = E/\gamma$ and $B_D = D/\gamma$. 

\subsection{Magnetic Field Orientation as a function of Resonance Frequencies}
The Hamiltonian for a spin-$1$ rhombic spin defect including the zero-field splitting and the Zeeman term is given by
\begin{equation} \label{H}
    \frac{\hat{H}}{h} = D\hat{S}_z^2 + E(\hat{S}_x^2 - \hat{S}_y^2) + \gamma \mathbf{B} \cdot \hat{\mathbf{S}}.
\end{equation}
where, $D$ and $E$ are the zero-field axial and transverse splitting parameters, $\gamma$ is the gyromagnetic ratio of the defect, and ${\hat{S}_x,\hat{S}_y,\hat{S}_z}$ are the spin-$1$ matrices, given by:
\begin{equation}
    \hat{S}_x = \frac{1}{\sqrt{2}}
                \begin{pmatrix}
                    0 & 1 & 0 \\
                    1 & 0 & 1 \\
                    0 & 1 & 0
                \end{pmatrix} \quad
    \hat{S}_y = \frac{1}{\sqrt{2}}
                \begin{pmatrix}
                    0 & -i & 0 \\
                    i & 0 & -i \\
                    0 & i & 0
                \end{pmatrix} \quad
    \hat{S}_z = 
                \begin{pmatrix}
                    1 & 0 & 0 \\
                    0 & 0 & 0 \\
                    0 & 0 & -1
                \end{pmatrix}.
\end{equation}
In Tab.~\ref{tab:parameters}, we have tabulated the Hamiltonian parameters for the spin-$1$ defect systems employed in our calculations. 
\begin{table}[h]
\begin{tabular}{|c|cccc|}
    \hline
    Defect & $D$ (GHz) & $E$ (MHz) & $E/D(\times10^{-3})$ & Linewidth (MHz)\\
    \hline
    hBN-C \cite{stern2024quantum}& 2.027 & -70 & 34.53 & 10 \\
    hBN-$\rm V_B^-$ \cite{gong2024isotope} & 3.48 & 60 & 17.24 & 55 \\
    NV- \cite{fujiwara2018observation} & 2.88 & 1 & 0.347 & 4\\
    4H-SiC \cite{PhysRevB.101.064102} & 1.3512 & 1.3 & 0.962 & 7 \\
    \hline
    \end{tabular}
\caption{\label{tab:zero-field_params} Zero-field splitting parameters $D$ and $E$, rhombicity $\left|E/D\right|$ and spectral linewidth for spin-$1$ defects employed in our calculations are tabulated. These values were used in the plots for Figs.~(1b) and (2) of the main text.}
\end{table}

We note that the spin matrices are traceless, and hence the only contribution to the trace of Eq.~(\ref{H}) originates from the zero-field splitting term
\begin{equation}
    D\hat{S}_z^2 + E(S_x^2 - S_y^2) =
                \begin{pmatrix}
                    D & 0 & E \\
                    0 & 0 & 0 \\
                    E & 0 & D
                \end{pmatrix} .
\end{equation}
Since we are interested in the difference between the eigenvalues of $\hat{H}$ to compute the resonant frequencies, we subtract the above Hamiltonian from a constant term $D\,\mathbf{\hat{S}}^2/3$ to simplify our calculations. 
Through this transformation, the general equation for $\hat{H}$ in the spherical-polar coordinates is given by
\begin{equation}
    \hat{H} =   \begin{pmatrix}
                    \frac{D}{3} + \gamma B\cos{\theta} & \frac{\gamma B\sin{\theta}}{\sqrt{2}}(\cos\phi-i\sin{\phi}) & E \\
                    \frac{\gamma B\sin{\theta}}{\sqrt{2}}(\cos\phi+i\sin{\phi}) & -\frac{2D}{3} & \frac{\gamma B\sin{\theta}}{\sqrt{2}}(\cos\phi-i\sin{\phi}) \\
                    E & \frac{\gamma B\sin{\theta}}{\sqrt{2}}(\cos\phi+i\sin{\phi}) & \frac{D}{3} - \gamma B\cos{\theta}
                \end{pmatrix} 
\end{equation}
The eigenvalues $\lambda$ of $\hat{H}$ are found by solving the characteristic polynomial:
\begin{align} \label{characteristic_poly}
    0 &= \lambda^3 - \left(\frac{1}{3}D^2 + E^2 + (\gamma B)^2\right)\lambda 
    +\frac{2D^3}{27} - \frac{2DE^2}{3} - (\gamma B)^2 \left(D(\cos^2\theta - \frac{1}{3})+E\sin^2\theta \cos 2\phi\right).
\end{align}
Since $\hat{H}$ is Hermitian, eigenvalues are real and the above equation can be expressed in a cubic form, given by
\begin{equation} \label{gen_cubic}
    (\lambda - \lambda_0)(\lambda - \lambda_1)(\lambda - \lambda_2) = \lambda^3 - (\lambda_0 + \lambda_1 +\lambda_2)\lambda^2 + (\lambda_0\lambda_1 + \lambda_1\lambda_2 + \lambda_0\lambda_2)\lambda -\lambda_0\lambda_1\lambda_2
\end{equation}
For square matrices, the trace of the matrix is the sum of the eigenvalues. This means that for traceless $\hat{H}$, $(\lambda_0 + \lambda_1 +\lambda_2) = 0$, so the characteristic polynomial can be simplified to a form:
\begin{equation} \label{simp_cubic}
    \lambda^3 + p\lambda + q; \quad p = (\lambda_0\lambda_1 + \lambda_1\lambda_2 + \lambda_0\lambda_2), \quad q= -\lambda_0\lambda_1\lambda_2
\end{equation}
The frequencies, $f_{as}, f_a, f_s$ are set by the differences between the eigenvalues:
\begin{align}
    f_{as} = \lambda_2 - \lambda_1 \\
    f_a = \lambda_1 - \lambda_0 \\
    f_s = \lambda_2 - \lambda_0 
\end{align}
The trace-restriction: $(\lambda_0 + \lambda_1 +\lambda_2) = 0$, allows us to solve for each eigenvalue in terms of $f_a$ and $f_s$:
\begin{align}
    \lambda_0 = -\frac{1}{3}(f_s + f_a) \\
    \lambda_1 = \frac{2}{3}f_a - \frac{1}{3}f_s \\
    \lambda_2 = \frac{2}{3}f_s - \frac{1}{3}f_a
\end{align}
With this, we rewrite $p$ and $q$ in terms of the resonant frequencies:
\begin{equation} \label{freq_terms}
    p = -\frac{1}{3}\left(f_a^2 + f_s^2 - f_af_s\right), \quad q = \frac{-2f_a^3 -2f_s^3 + 3f_af_s^2 + 3f_a^2f_s}{27}
\end{equation}
We compare the above equation with the characteristic polynomial in Eq.~(\ref{characteristic_poly}) to express the resonant frequencies in terms of the external magnetic field.
Equating the coefficient of $p$, we solve for $\gamma B$:
\begin{align} \nonumber
    - \left(\frac{1}{3}D^2 + E^2 + (\gamma B)^2\right) &= -\frac{1}{3}\left(f_a^2 + f_s^2 - f_af_s\right) \\ \label{B}
    (\gamma B)^2 &= -\frac{1}{3}\left(f_a^2 + f_s^2 - f_af_s - D^2 - 3E^2 \right)
\end{align}

Likewise, comparing the coefficient $q$, we isolate the angular terms:
\begin{align*}
    \frac{2D^3}{27} - \frac{2DE^2}{3} - (\gamma B)^2 \left(D(\cos^2\theta - \frac{1}{3})+E\sin^2\theta \cos 2\phi\right) &= \frac{-2f_a^3 -2f_s^3 + 3f_af_s^2 + 3f_a^2f_s}{27} \\
    \frac{2D^3 - 18DE^2  +2f_a^3 +2f_s^3 - 3f_af_s^2 - 3f_a^2f_s}{27} - \frac{2(\gamma B)^2D}{3}&=(\gamma B)^2 \sin^2\theta \left(-D+E \cos 2\phi\right) 
\end{align*}
Hence, we can derive the dependence of $\theta$ and $\phi$ on the resonant frequencies and the Hamiltonian paramaters, given by
\begin{equation} \label{theta}
    \sin^2\theta = \frac{1}{(\gamma B)^2(E \cos 2\phi-D)} \left[\frac{2D^3 - 18DE^2  +2f_a^3 +2f_s^3 - 3f_af_s^2 - 3f_a^2f_s}{27} - \frac{2(\gamma B)^2D}{3}\right]
\end{equation}
or for $\phi$:
\begin{equation} \label{phi}
    \cos2\phi = \frac{1}{(\gamma B)^2E\sin^2\theta}\left[\frac{2D^3 - 18DE^2  +2f_a^3 +2f_s^3 - 3f_af_s^2 - 3f_a^2f_s}{27} - \frac{2(\gamma B)^2D}{3}\right] + \frac{D}{E}
\end{equation}
We solve for Eq.~(\ref{B}), Eq.~(\ref{theta}), and Eq.~(\ref{phi}) to determine two of the three coefficients from $\{B,\theta,\phi\}$ given two of the three transition frequencies and the remaining coefficient. In Figs.~(3) and (4) of the main text, we vary $\theta$ and $\phi$ for a constant $B$.

We employ the Pythagorean identity to rewrite Eq.~(\ref{theta}) in terms of the cosine:
\begin{align} \nonumber
    \cos^2\theta &= 1 - \sin^2\theta \\ \nonumber
    &= 1- \frac{1}{(\gamma B)^2(E \cos 2\phi-D)} \left[\frac{2D^3 - 18DE^2  +2f_a^3 +2f_s^3 - 3f_af_s^2 - 3f_a^2f_s}{27} - \frac{2(\gamma B)^2D}{3}\right]  \\ \label{cos_theta}
    \cos^2\theta &= \frac{1}{(\gamma B)^2(D - E \cos 2\phi)} \left[\frac{2D^3 - 18DE^2  +2f_a^3 +2f_s^3 - 3f_af_s^2 - 3f_a^2f_s}{27}  + \frac{(\gamma B)^2D - 3(\gamma B)^2E\cos2\phi}{3}\right] 
\end{align}

It is instructive to estimate the dependence of $\theta$ and $\phi$ in the limit $\left|E/D\right| \ll 0$. For Eq.~(\ref{cos_theta}),
\begin{align} \nonumber
    \lim_{\left|E/D\right|\rightarrow{}0} \cos^2\theta &= \frac{2D^3 - 18DE^2 +2f_a^3 +2f_s^3 - 3f_af_s^2 - 3f_a^2f_s}{27(\gamma B)^2D} + \frac{1}{3} \\ \label{cos_theta_lim}
    &= \frac{2D^3 - 18DE^2 +2f_a^3 +2f_s^3 - 3f_af_s^2 - 3f_a^2f_s + 9(\gamma B)^2D}{27(\gamma B)^2D}. 
\end{align}

For a real $\theta$, we should have $0\leq\cos^2\theta\leq1$. Replacing $\cos^2\theta$ with the above limit:
\begin{equation}
    0\leq 2D^3 +2f_a^3 +2f_s^3 - 3f_af_s^2 - 3f_a^2f_s + 9(\gamma B)^2D \leq 27(\gamma B)^2D.
\end{equation}
For $E/D = 0$, The $m = \pm 1$ eigenstates are degenerate such that $f_a = f_s = D$:
\begin{align}
    0&\leq 2D^3  +2D^3 +2D^3 - 3D^3 - 3D^2 + 9(\gamma B)^2D \leq 27(\gamma B)^2D \\
    0&\leq 9(\gamma B)^2D \leq 27(\gamma B)^2D,
\end{align}
which is always true. However, considering $E = 0$ may lead to the non-physical inference that $\cos^2\theta$ is either less than 0 or greater than 1 \cite{lonard2026limits}.
\subsection{Resonance Frequencies as a function of Magnetic Field Orientation}
Here, we solve the eigenvalue problem to find resonance frequencies $f_a$, $f_s$ and $f_{as}$ as a function of $B$, $\theta$, and $\phi$. The resulting expressions for $f_a$, $f_s$, $f_{as}(B)$ were discussed in Section II of the main text.

For mathematical simplicity, we introduce the following coefficients:
\begin{align} \label{J_supp}
    J &= 27q = 2D^3 - 18DE^2 - 27\gamma^2 B^2 D \left[\left(\cos^2\theta - \frac{1}{3}\right) + \frac{E}{D}\sin^2\theta \cos 2\phi\right]; \\ 
    K &= -3p = D^2 + 3E^2 + 3\gamma^2 B^2;  \nonumber\\
    S &= f_a + f_s; \nonumber\\
    P &= f_a f_s. \nonumber
\end{align}
Substituting Eq.~(\ref{freq_terms}) we obtain
\begin{align} 
    P &= \frac{S^2-K}{3}, \nonumber \\ 
    J &= -2S^3 + 9PS.\label{J_simple}
\end{align}
With Eq.~(\ref{J_simple}) we solve for $S$:
\begin{equation}
    S = 2\sqrt{K}\cos\left[\frac{1}{3}\cos^{-1}\left(\frac{J}{2K^{3/2}}\right)\right]
\end{equation}
With these simplifications, we can write $f_a, f_s$ as:
\begin{equation}
    f_a = \frac{1}{2}\left(S - \sqrt{\frac{4}{3}K-\frac{1}{3}S^2}\right), \quad
    f_s = \frac{1}{2}\left(S + \sqrt{\frac{4}{3}K-\frac{1}{3}S^2}\right).
\end{equation}

By defining $\alpha = \cos^{-1}J/2K^{3/2}$ and through some rearrangements, we obtain the equations presented in the main text:
\begin{align}
    f_a(B,\theta,\phi) &= \sqrt{K}\Bigg[\cos\frac{\alpha}{3} - \frac{1}{\sqrt3}\sin\frac{\alpha}{3}\Bigg] \\ \label{f_ABC}
    f_s(B,\theta,\phi) &= \sqrt{K}\Bigg[\cos\frac{\alpha}{3} + \frac{1}{\sqrt3}\sin\frac{\alpha}{3}\Bigg] \\
    f_{as}(B,\theta,\phi) = f_s - f_a &= \frac{2\sqrt{K}}{\sqrt{3}}\sin\frac{\alpha}{3}.
\end{align}
\begin{figure}
    \centering
    \includegraphics[width=0.5\linewidth]{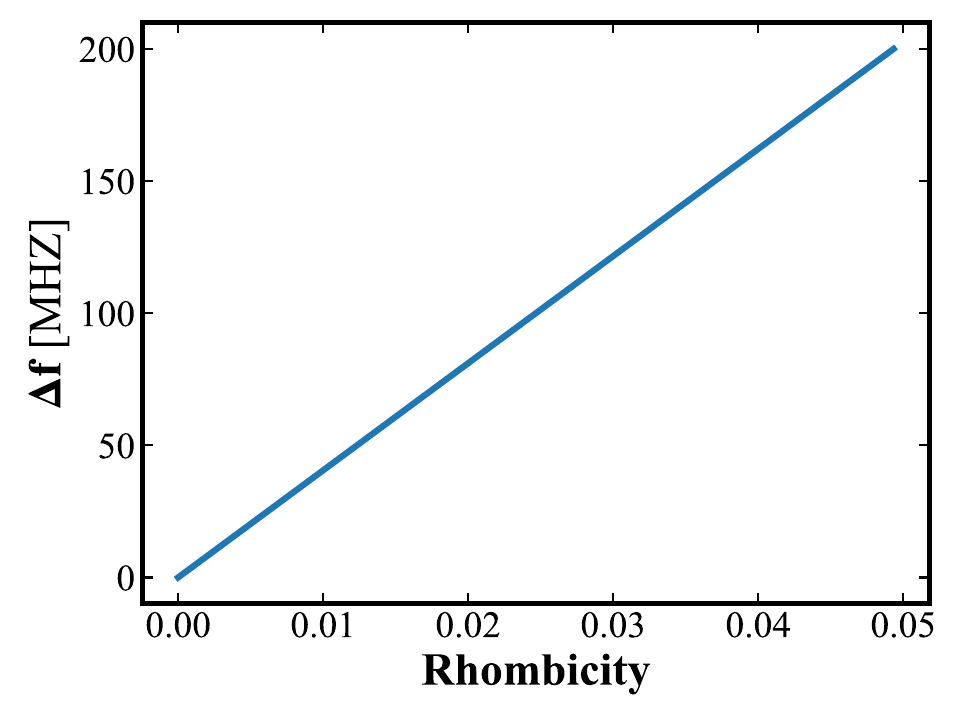}
    \caption{\label{fig:freqShift} Frequency shift ($\Delta f = f_s - f_a$) with no external magnetic field as a function of the spin defect rhombicity ($|E/D|$). Here, $D = 2.027$ GHz.}
\end{figure}
In Fig.~\ref{fig:freqShift}, we plot the difference between the two frequencies $f_s$ and $f_a$ at zero magnetic field as a function of the defect rhombicity. The two frequencies are separated by a term proportional to $\sin(\alpha/3)$. In the low-field limit, this quantity strongly depends on the rhombicity of the spin defect. 

\subsection{Angular Sensitivities of the Resonance Frequencies}
\begin{figure}[b]
    \centering
    \includegraphics[width=0.5\linewidth]{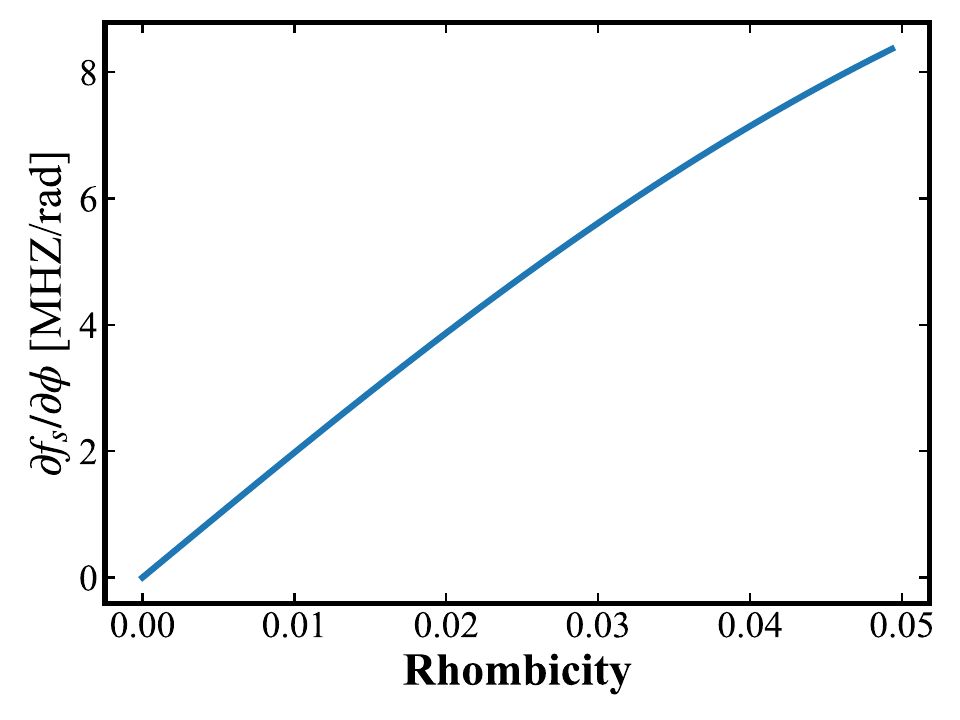}
    \caption{\label{fig:d_a_d_phi} Azimuthal frequency derivative ($\partial f_{s}/ \partial \phi$) as a function of Rhombicity of the spin defect ($|E/D|$). We choose $D = 2.027$ GHz and a magnetic field with magnitude 10 mT and $\theta = \phi = 45^{\circ}$.}
\end{figure}

Next, we derive the angular sensitivities of the resonant frequencies and compute them within the limit $B \ll B_E$ and $B \gg B_D$. 
Using the chain rule, we obtain:
\begin{equation} \label{eq:angle_diff}
     \frac{\partial f_i}{\partial \theta} = \frac{\partial f_i}{\partial \alpha} \frac{\partial \alpha}{\partial J} \frac{\partial J}{\partial \theta}, \quad 
     \frac{\partial f_i}{\partial \phi} = \frac{\partial f_i}{\partial \alpha} \frac{\partial \alpha}{\partial J} \frac{\partial J}{\partial \phi}
\end{equation}
where,
\begin{align}
    \frac{\partial f_a}{\partial \alpha} &= -\frac{\sqrt{K}}{3}\left(\frac{1}{\sqrt{3}}\cos(\frac{\alpha}{3}) + \sin(\frac{\alpha}{3})\right), \quad \frac{\partial f_s}{\partial \alpha} = \frac{\sqrt{K}}{3}\left(-\frac{1}{\sqrt{3}}\cos(\frac{\alpha}{3}) + \sin(\frac{\alpha}{3})\right), \\
    \frac{\partial \alpha}{\partial J} &= \frac{1}{2K^{3/2}\sqrt{1-\frac{J^2}{4K^3}}}, \\ \label{eq:diff_final}
    \frac{\partial J}{\partial \theta} &= 54(\gamma B)^2\cos\theta\sin\theta\left(D+E\cos2\phi\right), \quad
    \frac{\partial J}{\partial \phi} = -54(\gamma B)^2E\sin^2\theta\sin2\phi.
\end{align}
In Fig.~\ref{fig:d_a_d_phi}, we plot the azimuthal derivative $\partial f_s/\partial \phi$ as a function of defect rhombicity. We observe that the azimuthal derivative has a direct dependence on the rhombicity of the spin defect.
\subsubsection{$B \ll B_E$ limit}
From Eq.~(\ref{eq:diff_final}), we observe that for ${B\to0}$, $\partial J/\partial \theta = \partial J/\partial \phi = 0$. As such:
\begin{equation}
    \lim_{B \to 0} \frac{\partial f_{a,s}}{\partial \theta} = \lim_{B \to 0} \frac{\partial f_{a,s}}{\partial \phi} = 0
\end{equation}
Therefore, it is clear that the angular resolvability of the magnetometer requires $|B| > 0$, which is geometrically and physically consistent.
\subsubsection{$B \gg B_D$ limit}
In the limit as ${B\to \infty}$:
\begin{equation} \label{JK_limit}
    \lim_{B\to \infty }K = 3(\gamma B)^2 + \mathcal{O}(1); \quad
    \lim_{B \to \infty} J = -27B^2F + \mathcal{O}(1)
\end{equation}
with 
\begin{equation}
    F(\theta,\phi) = D\left(\cos^2(\theta)-\frac{1}{3}\right) - E\sin^2\theta\cos 2\phi
\end{equation}
Putting these together:
\begin{align}
    \lim_{B\to \infty } \frac{J}{2K^{3/2}} &= \frac{-27(\gamma B)^2F}{2(3(\gamma B)^2)^{3/2}} + \mathcal{O}(B^{-1}) = \frac{\sqrt{3}}{2}\frac{F}{B}+\mathcal{O}(B^{-3}) \\
    &= 0
\end{align}
Expanding $\alpha$, we obtain
\begin{equation} \label{alpha_limit}
    \lim_{B \to \infty} \alpha = \cos^{-1}\left(\frac{J}{2K^{3/2}}\right) = \frac{\pi}{2}
\end{equation}
Using Eq.~(\ref{JK_limit}) and Eq.~(\ref{alpha_limit}), we obtain 
\begin{equation}
    \frac{\partial f_{a(+),s(-)}}{\partial \alpha} = -\frac{\sqrt{K}}{3}\left(\frac{1}{\sqrt{3}}\cos(\frac{\alpha}{3}) \pm \sin(\frac{\alpha}{3})\right).
\end{equation}
Evaluating $\alpha$ in the large $B$ limit:
\begin{align}
    \cos(\frac{\alpha}{3}) &= \cos\left(\frac{\pi}{6}\right) \approx \frac{\sqrt{3}}{2}\\
    \sin(\frac{\alpha}{3}) &= \sin\left(\frac{\pi}{6}\right) \approx \frac{1}{2}.
\end{align}
Thus:
\begin{equation}
    \lim_{B\to \infty }\frac{\partial f_a}{\partial \alpha} = -\frac{\sqrt{K}}{3} = \frac{\sqrt{3}(\gamma B)}{3}, \quad 
    \lim_{B\to \infty }\frac{\partial f_{s}}{\partial \alpha} = 0
\end{equation}
$\partial \alpha / \partial J$ under this limit is given by
\begin{equation}
    \lim_{B \to \infty}\frac{\partial \alpha}{\partial J} = \lim_{B \to \infty}\frac{1}{2K^{3/2}\sqrt{1-\frac{J^2}{4K^3}}} = \frac{1}{6\sqrt{3}(\gamma B)^3}
\end{equation}
Together, the angular derivatives of $f_a$ are given by:
\begin{align} \label{fB_theta}
    \lim_{B\to \infty}\frac{\partial f_a}{\partial \theta} &= 3\sin\theta\cos\theta\left(D + E\cos2\phi\right)\\ \label{fB_phi}
    \lim_{B\to \infty}\frac{\partial f_a}{\partial \phi} &= -3\sin^2\theta\left(E\sin2\phi\right)
\end{align}
\begin{figure}
    \centering
    \includegraphics[width=0.7\linewidth]{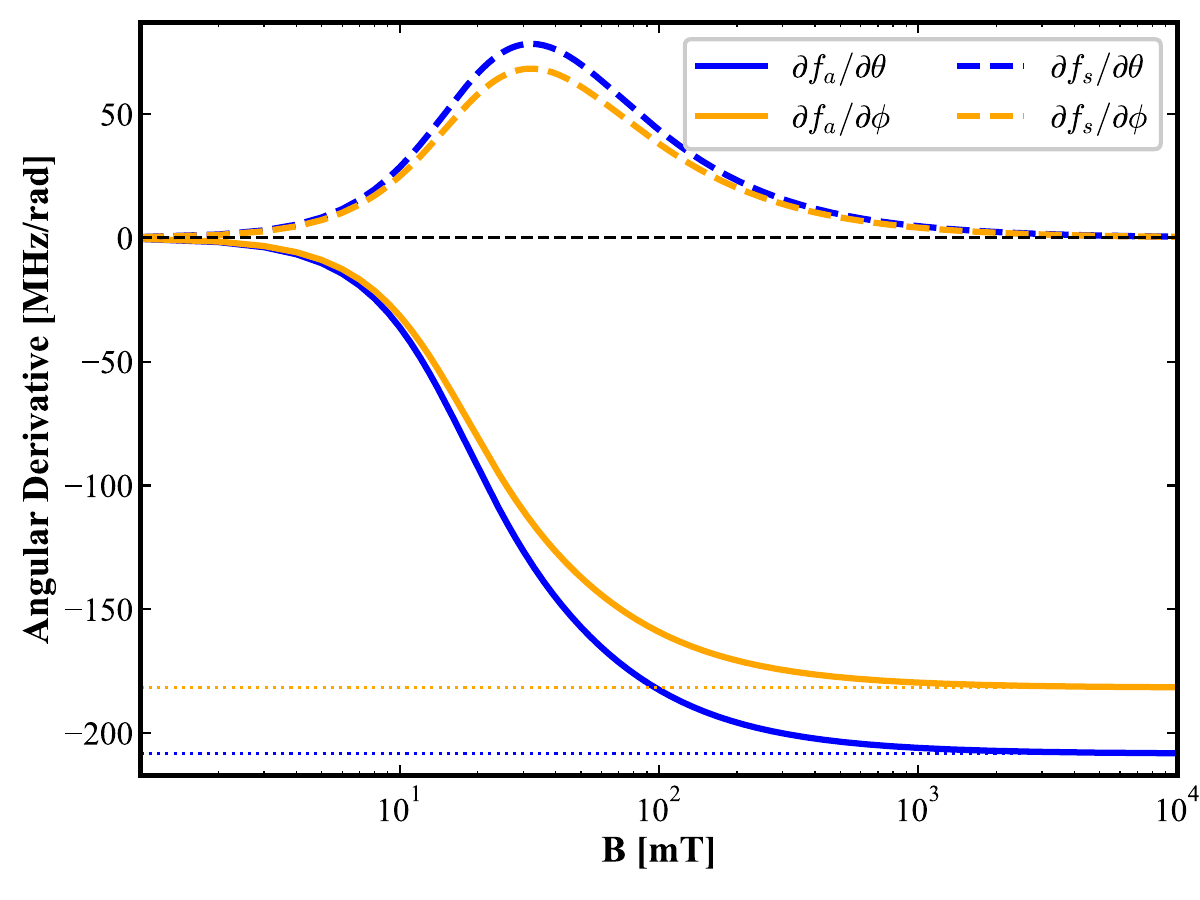}
    \caption{\label{figure1} Angular derivatives for ODMR frequencies with respect to B-field magnitude in mT. The chosen angles are $\theta = 92 ^{\circ}$ and $\phi = 60 ^{\circ}$ The horizontal dotted lines correspond to the equations given by Eq.~(\ref{fB_theta}) and Eq.~(\ref{fB_phi}).}
\end{figure}
The values for $\partial f_{a,s}/\partial \theta$ and $\partial f_{a,s}/\partial \phi$ are plotted in Fig.~\ref{figure1}. The low-$B$ and high-$B$ limiting behavior agrees with the analytically computed limits. In summary, all the derivatives go to 0 as B goes to 0, and the derivatives related to $f_s$ go to zero for large B, while the derivatives related to $f_a$ approach asymptotically constant values given by Eq.~(\ref{fB_theta}) and Eq.~(\ref{fB_phi}).
\section{Normalized Angular Gradients} 
While the angular derivatives given by Eqs.~(\ref{eq:angle_diff}-\ref{eq:diff_final}) are useful to study the asymptotic behavior of the orientation sensitivity of a defect, they do not directly determine the optimal choice for the bias field. The angular derivatives scale with field magnitude $B$, and therefore fail to isolate the orientation sensitivity with respect to angles $\phi$ and $\theta$. To address this, we can normalize the derivatives to obtain the gradients:
\begin{equation}
    \Gamma_{\theta,a,s} = \frac{1}{B}\frac{\partial f_{a,s}}{\partial \theta}, \quad \Gamma_{\phi,a,s} = \frac{1}{B\sin \theta}\frac{\partial f_{a,s}}{\partial \phi}
\end{equation}
These are the appropriate quantities to use when evaluating different choices of bias field, since small changes in $\theta$ and $\phi$ correspond to equivalent changes in absolute magnetic field regardless of the magnitude of the external field. Thus, $\Gamma_{\theta,a,s}$ and $\Gamma_{\phi,a,s}$ properly quantify the spin anisotropy at arbitrary choices of bias field.
\begin{figure}
    \centering
    \includegraphics[width=0.7\linewidth]{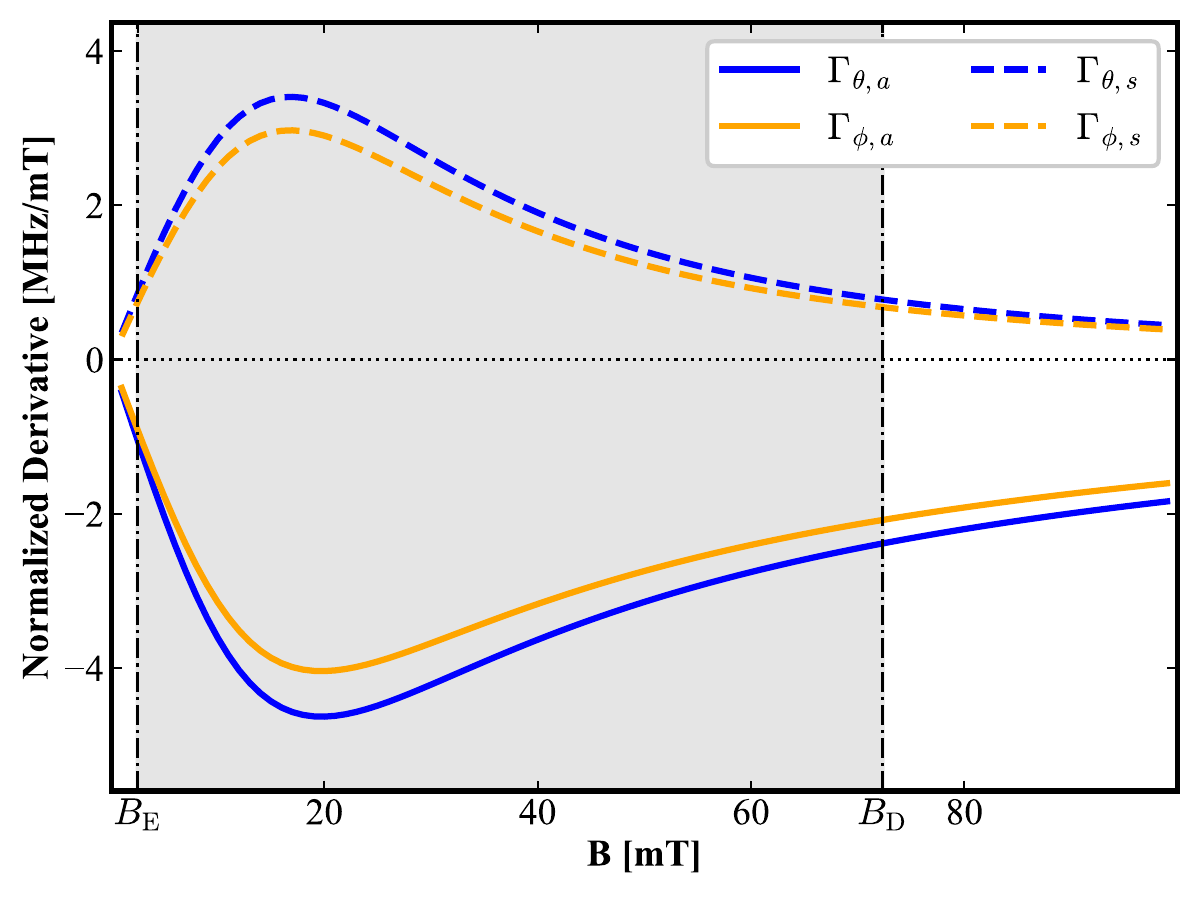}
    \caption{\label{figure2}Normalized angular derivatives for ODMR frequencies with respect to B-field magnitude in mT. The chosen angles are $\theta = 92 ^{\circ}$ and $\phi = 60 ^{\circ}$. The vertical lines correspond to the field values $B_E=E/\gamma$ and $B_D=D/\gamma$. The shaded region between $B_E$ and $B_D$ is the region identified in the main text as optimal for bias field magnitude.}
    \label{fig:placeholder}
\end{figure}

Each component of the normalized gradients $\Gamma_{\theta,a,s}$, and $\Gamma_{\phi,a,s}$ are plotted as a function of external field magnitude in Fig.~\ref{figure2}. We observe that for low-$B$ field, the normalized angular gradients increase linearly with $B$. The maxima for all normalized angular gradients are in the crossover regime $B_E < B < B_D$, discussed in the main text of the paper. Increasing the bias field strength further lowers the angular sensitivity, again agreeing with our discussion on the optimal bias field set by the rhombicity of the spin defect. Empirically, this optimal field strength is consistent for any choice of bias field angle.

\section{Lindblad Master Equation for Open Quantum Systems}\label{sec:lindblad}
As discussed in the main text, we consider an open quantum system with a single rhombic spin-$1$ defect interacting with the Markovian environment. We employ an electronic structure of the spin defect composed of three ground $(\ket{g_i})$, three excited $(\ket{e_i})$, and a single intermediate steady state $(\ket{S})$. We solve for the steady state of the spin-$1$ defect to determine the ODMR spectrum as a function of the microwave frequency $\Omega_{MW}$. We describe the time evolution of the density matrix $\rho$ using a Lindblad master equation solver, which allows us to evaluate both the unitary evolution (determined by the Hamiltonian $H'$) and stochastic decoherence processes, colloquially referred to as quantum ``jumps." Solving the master equation dynamics allows us to evaluate the ODMR contrast by comparing the steady state for Hamiltonians with and without microwave driving.

The Lindblad master equation is given by:
\begin{equation} \label{Lindblad}
    \frac{d\rho}{d t} = \frac{-i}{\hbar}[H',\rho] + \sum_j \left(L_j\rho L_j^\dagger - \frac{1}{2}\{L_j^\dagger L_j,\rho\}\right),
\end{equation}
where $H' = H + H_{\rm MW}$ describes the unitary evolution of the system. $H$ is the spin-1 Hamiltonian given in Eq.~(1) of the main text, and $H_{\mathrm{MW}} = \gamma\sin(\Omega_{\rm MW}t)\mathbf{B_{MW}}\cdot\mathbf{S}$ corresponds to the coherent microwave source. For the results presented in the main text, the magnitude $B_{\rm MW}$ is set to $0.1\,$mT. 

The jump operators and damping rates for the Lindblad simulation are shown in Table \ref{tab:parameters}. $\Gamma_{\rm{g\rightarrow e}}$ and $\Gamma_{\rm{e\rightarrow g}}$ refer to stimulated excitation and spontaneous emission rates, which we assume to be identical for each of the three spin-conserving optical transitions. Operators labeled $k_{e_i \rightarrow S}$ and $k_{S \rightarrow g_i}$ correspond to intersystem crossing (ISC) rates into and out of the singlet state, respectively.  We also note that $\Gamma_{\rm{g}\rightarrow\rm{e}}$ is reported with respect to laser power, which we set to 150 $\mu$W to saturate all 3 resonant transitions at our chosen microwave field strength.

\begin{table*}
\begin{ruledtabular}
\begin{tabular}{cccccccccc}
        $\Gamma_{\text{g}\rightarrow{}\text{e}}$ &
        $\Gamma_{\text{e}\rightarrow{}\text{g}}$ & 
         $k_{\rm e_x \rightarrow{}S}$ &
         $k_{\rm e_y \rightarrow{}S}$ &
         $k_{\rm e_z \rightarrow{}S}$ &
         $k_{\rm S \rightarrow{}g_x}$ &
         $k_{\rm S \rightarrow{}g_y}$ &
         $k_{\rm S \rightarrow{}g_z}$ &
         $\Gamma_{T_1}$ &
         $\Gamma_{T_2}$\\
         \hline
         $\sum_i \ketbra{e_i}{g_i}$ & $\sum_i \ketbra{g_i}{e_i}$ & $\ketbra{S}{e_x}$ & $\ketbra{S}{e_y}$ & $\ketbra{S}{e_z}$ & $\ketbra{e_x}{S}$ & $\ketbra{e_y}{S}$ & $\ketbra{e_z}{S}$& $\sum_{i\neq j} \ketbra{g_i}{g_j}$ & $\ketbra{g_y}{g_y}$ - $\ketbra{g_z}{g_z}$\\
         \hline
         0.92 kHz/$\rm{\mu}W$&
         163 MHz & 44.2 MHz & 190 MHz & 5.4 MHz & 143 kHz & 675 kHz & 2 kHz & 3.2 kHz & 1 MHz\\
\end{tabular}
\end{ruledtabular}
\caption{\label{tab:parameters} Parameters employed in Lindblad master equation solvers to calculate the ODMR spectrum of hBN-C. The first row gives the name of the operator as shown in Figure 1(a) of the main text. The second row gives the form of each operator in the Hilbert space spanned by $\rho$. The third row gives the rates for each operator. Excitation rate $\Gamma_{\rm{g}\rightarrow\rm{e}}$ is given with respect to laser power, which was set to 150 $\mu$W for all results.}
\end{table*}

Our protocol allows us to evaluate the ODMR spectrum under an arbitrary magnetic field. An external B-field changes the evaluation of Eq.~(\ref{Lindblad}) in two ways. First, the Zeeman term in $H$ ($\gamma \mathbf{B}\cdot\mathbf{\hat S}$) will shift the ground state eigenenergies, and therefore the resonant transition frequencies as probed by $\Omega_{\rm MW}$, translating each Lorentzian peak in the ODMR spectrum. Secondly, the ISC terms $k_{\rm S \rightarrow g_i}$ and $k_{\rm e_i \rightarrow S}$ are adjusted in accordance with the mixing of their respective eigenstates. Specifically, the Zeeman-shifted eigenstates can be expressed as a mixture with respect to the zero-field basis: $\ket{g_i'} = \sum_j a_{ij}\ket{g_j}$ and $\ket{e_i'} = \sum_j b_{ij}\ket{e_j}$. The coefficients $a_{ij}$ and $b_{ij}$ relate the shifted ISC rates to the zero-field ISC rates via $k_{\rm{S \rightarrow g_i}}' = \sum_j |a_{ij}|^2k_{\rm{S \rightarrow g_j}}$ and $k_{\rm{e_i \rightarrow S}}' = \sum_j |b_{ij}|^2k_{\rm{e_j \rightarrow S}}$. This is equivalent to the general transition rate mixing described by Tetienne et al. under the assumption that the optical transitions are spin-preserving \cite{tetienne2012magnetic}. Transforming the ISC rates in this manner changes the ODMR contrasts as a function of magnetic field, generally reducing or even completely quenching the signal for certain choices of $\mathbf{B}$. 

Using the given parameters, we compute the steady state as a function of microwave frequency and strength: $\rho_{\mathrm{ss}}(\Omega_{\rm MW},B_{\mathrm{MW}})$. We compute the steady-state photoluminescence, PL$_{\rm{ss}}$, of each defect as the population in the excited state multiplied by the spontaneous emission rate: $\mathrm{PL_{ss}}(\Omega_{\rm MW},B_{\mathrm{MW}}) = \Gamma_{\rm e\rightarrow g}\sum_{j=x,y,z}\bra{e_j}\rho_{\rm ss}(\Omega_{\rm MW},B_{\mathrm{MW}})\ket{e_j}$. The ODMR contrast we report in Figure 1(d) of the main text is then given by comparing the steady state to the no-microwave steady state:
\begin{equation}
    \mathrm{contrast} = \frac{\mathrm{PL_{ss}}(\Omega_{\rm MW},B_{\mathrm{MW}}) - \mathrm{PL_{ss}}(\Omega_{\rm MW},0)}{\mathrm{PL_{ss}(\Omega_{\rm MW},0)}}.
\end{equation}

The protocol described here and in the main text are specific to the continuous-wave ODMR (cwODMR), where the laser and microwave pulses are both continuous. 
\section{Analytical Expression for the Fisher Information Matrix}
Here, we derive the classical Fisher information matrix that we present in the main text. We consider a Poisson distribution for photon counting statistics and assume a Lorentzian lineshape for all ODMR peaks.  This allows us to evaluate the matrix components $\mathcal{I}_{ij}$ as a function of ODMR contrast, linewidth, and photon count.
\subsection{Sensitivity and Fisher Information}
The sensitivity $\eta$ with respect to a parameter $\alpha$ (i.e. $\eta_\alpha$) is defined as the smallest resolvable field $\delta B_{min,\alpha}$ times the square root of the average time $t$ \cite{taylor2008high},
\begin{equation} \label{sens_def}
    \eta_\alpha = \delta B_{min,\alpha} \sqrt{t},
\end{equation}
$\delta B_{min}$ is given by the Cram\'er-Rao Bound (CRB), which states that the resolvability is lower-bounded by the square root of the inverse Classical Fisher Information Matrix (CFIM):
\begin{equation} \label{CRB}
    \delta B_{min,\alpha} \geq \sqrt{[\mathcal{I}^{-1}]_{\alpha \alpha}}.
\end{equation}
For an ODMR spectrum, the photon counts at each microwave frequency $f$ is given by a Poisson distribution with average $\lambda_f$. This gives a CFIM of the form:
\begin{equation} \label{CFIM}
        \mathcal{I}_{ij} = \sum_f \frac{1}{\lambda_f} \frac{\partial \lambda_f}{\partial B_i} \frac{\partial \lambda_f}{\partial B_j}; \quad i, j = \{\phi,\theta\}.
\end{equation}
For a collection time $t$, the photon count is given by $\lambda_f = rt$, where $r$ is the photon count rate. We express $r$ as a function of microwave frequency $f$ and magnetic field $\mathbf{B}$ as
\begin{equation} \label{r}
    r(f, \mathbf{B}) = R[1 + CL(f - f_0(\mathbf{B}))]
\end{equation}
where $R$ is the photon emission rate in the absence of a microwave, $C$ is the ODMR contrast, and $L(f - f_0)$ is a normalized distribution centered at $f_0 = \{f_{as}, f_{a}, f_s\}$. This relationship provides a pathway to compute Fisher information from the ODMR spectrum. For a spectrum with fixed frequency resolution, we can compute the Fisher information element-wise with respect to $f$:
\begin{equation} \label{I_k}
    \mathcal{I}^{(f)}_{ij} = \frac{t}{r} \left( \frac{\partial r}{\partial B_i} \right) \left( \frac{\partial r}{\partial B_j} \right)
\end{equation}
Each element in $\mathcal{I}^{(f)}_{ij}$ is proportional to $t$, so we can consider the information rate $\mathcal{I}' = \mathcal{I}/t.$ The inverse of $\mathcal{I} = t\mathcal{I}'$ in Eq.~(\ref{CRB}) defines the minimum uncertainty of the $B$-field, given by 
\begin{equation}
\delta B_{min,\alpha} \geq \frac{1}{\sqrt{t}}\sqrt{[\mathcal{I}'^{-1}]_{\alpha \alpha}}    
\end{equation}
Hence, the sensitivity of the quantum magnetometer is defined as
\begin{equation}
    \eta_\alpha \geq \sqrt{[\mathcal{I}'^{-1}]_{\alpha \alpha}}
\end{equation}

\begin{figure} 
    \centering
    \includegraphics[width=0.6\linewidth]{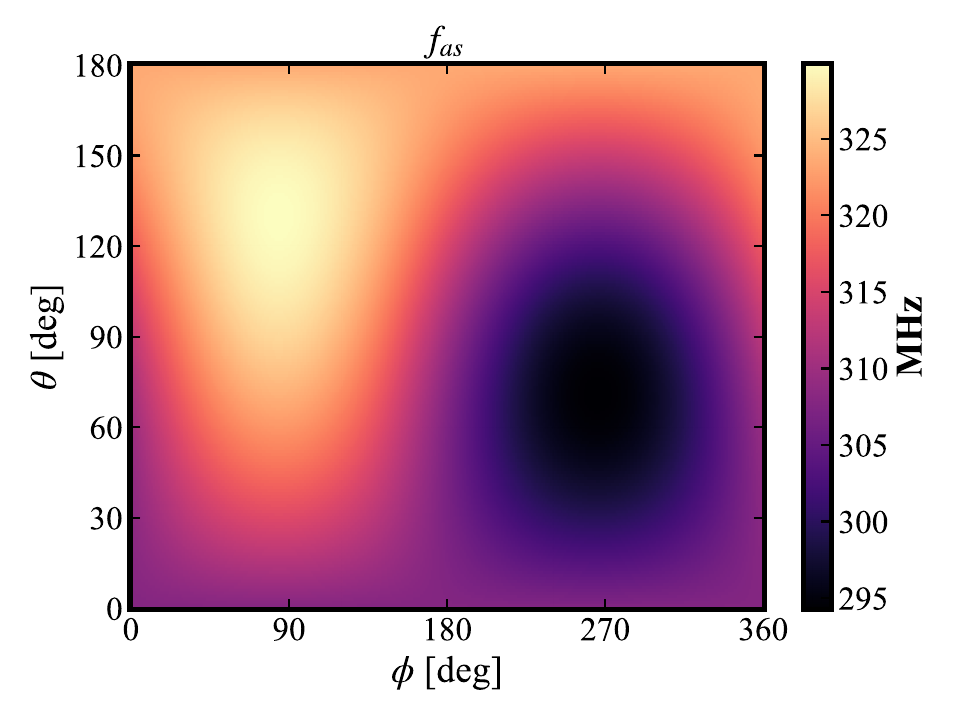}
    \caption{\label{fig:f_as}Transition frequency $f_{as}$ as a function of external field orientations ($\theta$,$\phi$). The external field is considered to be  of magnitude $1\,$mT. As with Figs.~3c \& 3d of the main text, the bias field is considered at an orientation $\theta_\mathrm{bias} = 92^{\circ}$ and $\phi_\mathrm{bias} = 60^{\circ}$ with magnitude $25\,$mT.}
\end{figure}

\begin{figure} 
    \centering
    \includegraphics[width=1\linewidth]{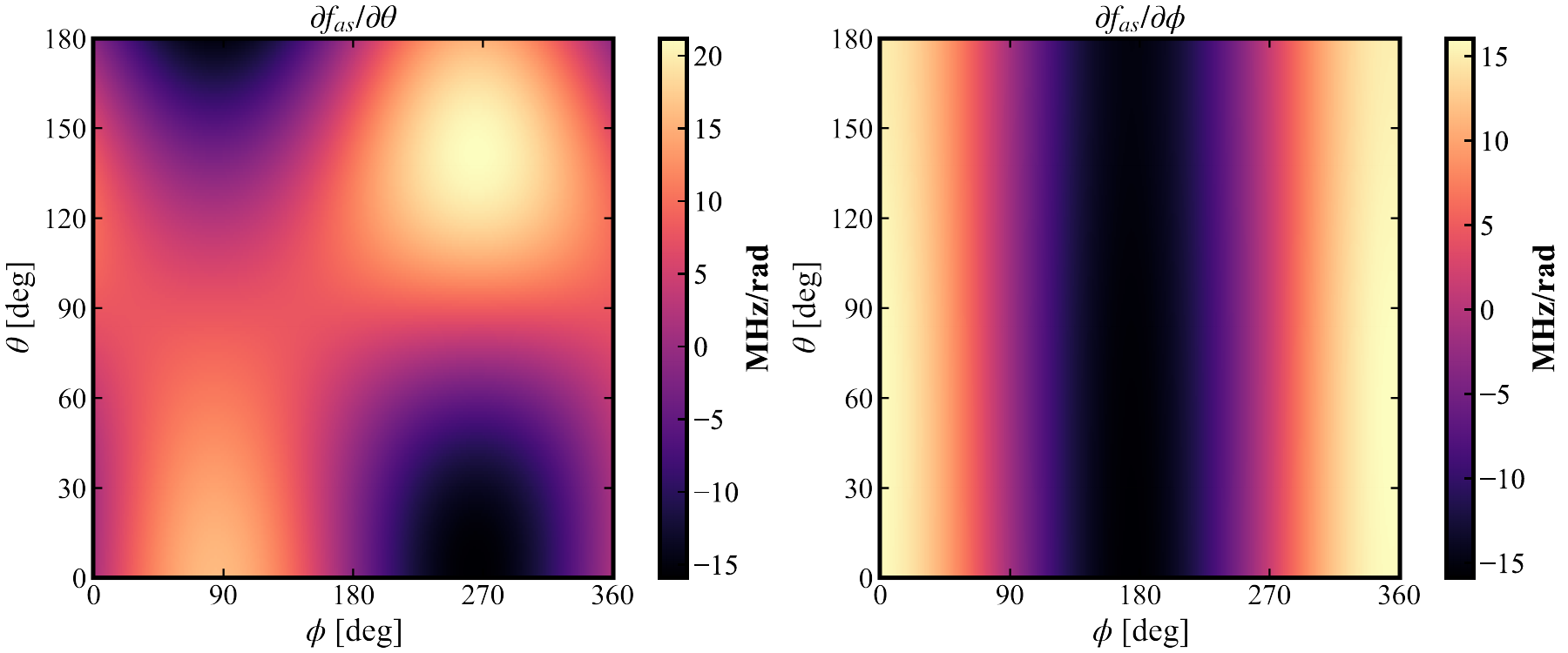}
    \caption{\label{fig:diff_as}Angular derivatives $\partial f_{as}/\partial \theta$ and $\partial f_{as}/\partial \phi$ as a function of external field orientations ($\theta$,$\phi$). As in Fig.~3 from the main text, the external field has a magnitude of 1 mT. As with Figs.~3c \& 3d from the main text, the bias field has an orientation $\theta_\mathrm{bias} = 92^{\circ}$ and $\phi_\mathrm{bias} = 60^{\circ}$ and a magnitude of 25 mT.}
\end{figure}

Thus, we compute the information rate $\mathcal{I}'$ in our subsequent analysis for a fixed $t$. Using chain rule, we compute
\begin{equation} \label{r_chain}
    \frac{\partial r}{\partial B_i} = \frac{\partial r}{\partial f_0} \frac{\partial f_0}{\partial B_i}.
\end{equation}
$\partial f_0 / \partial B_i$ can be numerically approximated by a central derivative analysis of the frequencies. As an example, we plot $f_{as}$ as a function of $\theta$ and $\phi$ of the external field in Fig.~(\ref{fig:f_as}), and the corresponding derivatives $\partial f_{as}/\partial \theta$ and $\partial f_{as}/\partial \phi$ are plotted in Fig.~(\ref{fig:diff_as}).

From Eq.~(\ref{r}), we obtain
\begin{equation}
    \frac{\partial r}{\partial f_0} = RC \frac{\partial L}{\partial f_0}
\end{equation}

When we consider $L$ to be a Lorentzian centered around $f_0$:
\begin{equation}
    L(f-f_0) = \frac{1}{1+(2(f-f_0)) / \Delta f)^2},
\end{equation}
and the derivative with respect to $f_0$ is maximized at $(f-f_0) = \pm \frac{\Delta f}{2\sqrt{3}}$, which has $L'(f-f_0) = \mp \frac{3\sqrt{3}}{4\Delta f}$ and $L(f-f_0) = 3/4$. After substitutions, Eq.~(\ref{r_chain}) can be simplified as
\begin{equation}
    \frac{\partial r}{\partial B_i} = \frac{3\sqrt{3}}{4}\frac{RC}{\Delta f}\frac{\partial f_0}{\partial B_i}.
\end{equation}
Further, $r = R(1+\frac{3}{4}C)$, Hence the analytical expression for the Fisher information rate is given by
\begin{align} \nonumber
    \mathcal{I}'^{(f)}_{ij} &= \frac{1}{r} \left( \frac{3\sqrt{3}}{4}\frac{RC}{\Delta f}\frac{\partial f_0}{\partial B_i} \right) \left( \frac{3\sqrt{3}}{4}\frac{RC}{\Delta f}\frac{\partial f_0}{\partial B_j} \right) \\ \nonumber &= \frac{1}{R(1+\frac{3}{4}C)} \frac{27}{16} \left(\frac{RC}{\Delta f}\right)^2 \frac{\partial f_0}{\partial B_i} \frac{\partial f_0}{\partial B_j}
\end{align}
We determine $R$, $C$, and $\Delta f$ with our Lindblad simulations described in Sec.~\ref{sec:lindblad}. $R$ is the photoluminescence in the absence of the microwave, and $C$ and $\Delta f$ are found by fitting the simulated ODMR spectrum with Lorentzian and extracting the fit parameters.
\begin{figure}
    \centering
    \includegraphics[width=0.6\linewidth]{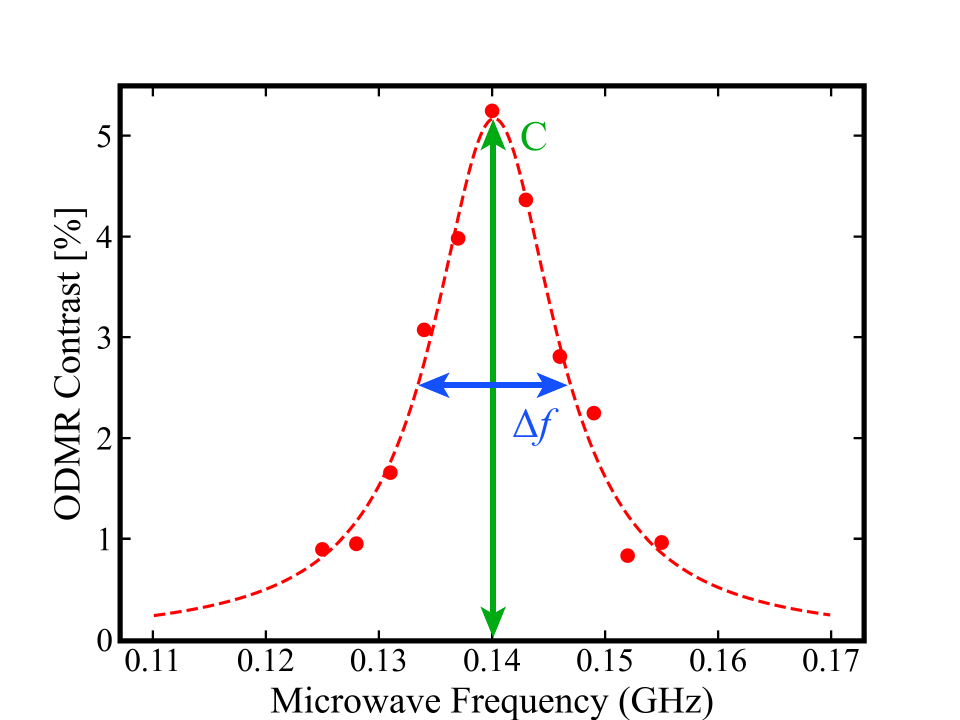}
    \caption{Simulated ODMR spectra for the $f_{as}$ transition. The constants $C$ and $\Delta f$ can be extracted directly from the Lorentzian fit. Here, $C = 5.17 \%$ and $\Delta f = 13.2$ MHz.}
    \label{fig:placeholder}
\end{figure}
Summing over the three transitions $f_a,f_s, f_{as}$, we obtain the expression for Fisher information presented in the main text, given by:
\begin{equation} \label{CFIM_general}
    \mathcal{I}_{ij} = \sum_{k=as,a,s} \mathcal{I}^{(f_k)}_{ij} = \sum_k \frac{1}{R(1+\frac{3}{4}C_k)} \frac{27}{16} \left(\frac{RC_k}{\Delta f_k}\right)^2 \frac{\partial f_k}{\partial B_i} \frac{\partial f_k}{\partial B_j}
\end{equation}
We evaluate this sum to obtain the CFIM elements, which we use to plot Figs.~3 and 4 shown in the main text.
\section{Correlated Resolution Metric}
Quantifying the performance of quantum magnetometers using the single-parameter CRBs is insufficient, as they do not capture correlation between the field angles. For a two-parameter estimation problem, we want to describe the overall error using a quantity related to the product of single-parameter errors, i.e. an ``error area" with units $\delta \theta \times\delta\phi$. An accurate estimate of this ``error area" is not simply the product of the variances: $\sigma_\theta \sigma_\phi$, since the transition frequencies $f_{as}, f_a, f_s$ have a non-trivial relationship to the $B$-field angles $\theta$ and $\phi$. The mapping from $B$-field angles to transition frequencies is such that the off-diagonal elements of the FI matrix, $\mathcal{I}_{\theta\phi}$ are generally non-zero. This means there will be correlations between $\theta$ and $\phi$, which contribute to the error area in orientation estimation.

We are interested in the set of random experimental outcomes $\bm x = (\theta,\phi)$. Assuming an unbiased estimator, the expectation of $\bm x$ approaches the ground truth: $\langle \bm x \rangle = \bm \mu = (\overline{\theta},\overline{\phi})$. We consider the set of random Euclidean distances between experimental outcomes and their true values: $\delta \bm{x} = \bm{x} - \bm{\mu} = (\delta\theta,\delta\phi)$. The covariance matrix of $\delta\bm x$ is denoted $\Sigma$, which is lower bounded by the CRB: $\Sigma \ge \mathcal{I}^{-1}$.

The multivariate distribution $P(\mathbf{x})$ is given by:
\begin{equation}
    P(\mathbf{x}) 
    = \frac{1}{2\pi|\Sigma|^{1/2}}\exp\left[-\frac{1}{2}(\delta\bm x)\Sigma^{^-1}(\delta\bm x)^T\right] 
    = \frac{1}{2\pi|\Sigma|^{1/2}}\exp\left[-\frac{d_M^2}{2}\right].
\end{equation}
where the Mahalanobis distance of the distribution is defined as \cite{DEMAESSCHALCK20001},
\begin{equation}
    d_M(\delta\bm x) = \sqrt{(\delta\bm x)\Sigma^{^-1}(\delta\bm x)^T}.
\end{equation}
$d_M$ is the natural metric to use for describing the probabilistic distance between an outcome and its expected value. Outcomes corresponding to an equal probability density are described by contours of constant $d_M$:
\begin{equation} \label{equiDensity}
    d^2_M = (\delta\bm x)\Sigma^{^-1}(\delta\bm x)^T = k.
\end{equation}
$\Sigma$ is a symmetric matrix, so it can be diagonalized as $\Sigma = P\Lambda P^T$, where $\Lambda$ is a diagonal matrix containing the eigenvalues of $\Sigma$ and $P$ is an orthogonal matrix. Using $\delta \bm x' = P\delta \bm x$, we can then simplify Eq.~(\ref{equiDensity})
\begin{equation}
    k = \delta \bm x' \Lambda^{-1} (\delta \bm x')^T 
    = \frac{\delta \theta'^2}{\lambda_1} + \frac{\delta \phi ^2}{\lambda_2}
\end{equation}
The ellipse defined by this equation has semi-major and -minor axes with length $\sqrt{k\lambda_1}$ and $\sqrt{k\lambda_2}$ and therefore area $k\pi\sqrt{\lambda_1\lambda_2} = k\pi\sqrt{\det\Sigma}$ (in the last step, we use the fact that the product of the eigenvalues of a matrix is equal to its determinant). The CRB gives the lower bound on the area surrounding the ground truth values ($\overline{\theta}$ and $\overline{\phi}$) by a quantity proportional to our correlated resolution metric:
\begin{equation}
    \zeta = \pi\sqrt{\det(\mathcal{I}^{-1})}
\end{equation}
\begin{table*}
\begin{tabular}{|c|ccccc|}
    \hline
    $B$ (mT) & $4\pi$ & $4\pi\times10^{-1}$ & $4\pi\times10^{-2}$ & $4\pi\times10^{-3}$ & $4\pi\times10^{-4}$ \\
    \hline
    0.05 & 17.567 & 100.000 & 100.000 & 100.000 & 100.000 \\
    1 & 0.036 & 0.356 & 3.565 & 38.721 & 100.000 \\
    5 & 0.005 & 0.017 & 0.123 & 1.302 & 14.715 \\
    10 & 0.001 & 0.006 & 0.018 & 0.220 & 2.601 \\
    50 & 0.000 & 0.000 & 0.003 & 0.026 & 0.192 \\
    100 & 0.000 & 0.000 & 0.002 & 0.011 & 0.065 \\
    \hline
\end{tabular}
\caption{\label{tab:deadzones} Deadzone percentages for the values of $B$, corresponding to the field magnitudes used in Fig.~4 of the main text. Each column corresponds to the chosen threshold for correlated resolution metric $\zeta$.}
\end{table*}

\subsection{Deadzones}
As shown in Figs.~3 and 4 in the main text, the CRBs and correlated resolution metrics can be suppressed through an optimal choice for bias field or by increasing the strength of the field being measured. However, these plots also reveal bright rings around the sphere, which we define as deadzones. The deadzones emerge regardless of choice of bias field or measured field magnitude. The CRBs and correlated resolution metrics in these plots are related to the inverse of the Fisher information matrix, which diverges when the determinant of the matrix vanishes. Therefore, to understand the nature of these deadzones, it is necessary to consider the form of $\mathcal{I}$ and establish field conditions that satisfy $\det(\mathcal I) = 0$.
Recall that the CFIM is given by Eq.~(\ref{CFIM_general}):
\begin{equation} \nonumber
    \mathcal{I}_{ij} = \sum_{k=a,s,as} \frac{1}{R(1+\frac{3}{4}C_k)} \frac{27}{16} \left(\frac{RC_k}{\Delta f_k}\right)^2 \frac{\partial f_k}{\partial B_i} \frac{\partial f_k}{\partial B_j} = \sum_k \alpha_{f_k} \partial_i k \partial_j k
\end{equation}
where, $\alpha_{f_k} = \frac{1}{R(1+\frac{3}{4}C_k)} \frac{27}{16} \left(\frac{RC_k}{\Delta f_k}\right)^2$. We assume that the ODMR contrast and linewidth is invariant to small changes in $B_\theta$ and $B_\phi$. This is a reasonable assumption for the case where the unknown field has a much smaller magnitude than the bias field.  Additionally, we utilize the shorthand $\partial f_k/\partial B_i \equiv \partial_i f_k$.

We can then evaluate this sum for the full matrix via diagonal elements $\mathcal{I}_{\theta\theta}$ and $\mathcal{I}_{\phi\phi}$, and off-diagonal element $\mathcal{I}_{\theta\phi}$:
\begin{equation}
    \mathcal{I} = \sum_{k=as,a,s}  \alpha_{f_k} \begin{pmatrix}
            (\partial_\theta f_k)^2 & \partial_\theta f_k \partial_\phi f_k \\
            \partial_\phi f_k \partial_\theta f_k & (\partial_\phi f_k)^2  
            \end{pmatrix} 
\end{equation}

The determinant of $\mathcal{I}$ is given by
\begin{align} \nonumber
    \det(\mathcal{I}) &= [\alpha_{f_{as}}(\partial_\theta f_{as})^2 + \alpha_{f_a}(\partial_\theta f_a)^2 + \alpha_{f_s}(\partial_\theta f_s)^2][\alpha_{f_{as}}(\partial_\phi f_{as})^2 + \alpha_{f_a}(\partial_\phi f_a)^2 + \alpha_{f_s}(\partial_\phi f_s)^2] \\ \nonumber
    &\quad ... - [\alpha_{f_{as}}\partial_\theta f_{as}\partial_\phi f_{as}  + \alpha_{f_a}\partial_\theta f_a\partial_\phi f_a + \alpha_{f_s}\partial_\theta f_s\partial_\phi f_s]^2 \\ \label{det_unsimp}
    &= \alpha_{f_{as}}\alpha_{f_a}(\partial_\theta f_{as} \partial_\phi f_a - \partial_\phi f_{as} \partial_\theta f_a)^2 + \alpha_{f_{as}}\alpha_{f_s}(\partial_\theta f_{as} \partial_\phi f_s - \partial_\phi f_{as} \partial_\theta f_s)^2 + \alpha_{f_a}\alpha_{f_s}(\partial_\theta f_a \partial_\phi f_s - \partial_\phi f_a \partial_\theta f_s)^2.
\end{align}
We substitute $f_{as} = f_s - f_a$ to simplify the first term:
\begin{align}
    \alpha_{f_{as}}\alpha_{f_a}(\partial_\theta f_{as} \partial_\phi f_a - \partial_\phi f_{as} \partial_\theta f_a)^2 &= \alpha_{f_{as}}\alpha_{f_a}((\partial_\theta f_s - \partial_\theta f_a) \partial_\phi f_a - (\partial_\phi f_s - \partial_\phi f_a) \partial_\theta f_a)^2 \\
    &= \alpha_{f_{as}}\alpha_{f_a}(\partial_\theta f_s\partial_\phi f_a - \partial_\phi f_s\partial_\theta f_a)^2.
\end{align}
We can simplify Eq.~(\ref{det_unsimp}) as
\begin{equation}
    \det(\mathcal{I}) = (\alpha_{f_{as}}\alpha_{f_a}+\alpha_{f_{as}}\alpha_{f_s}+\alpha_{f_{a}}\alpha_{f_s})(\partial_\theta f_a \partial_\phi f_s - \partial_\phi f_a \partial_\theta f_s)^2
\end{equation}

\begin{figure}
    \centering
    \includegraphics[width=1\linewidth]{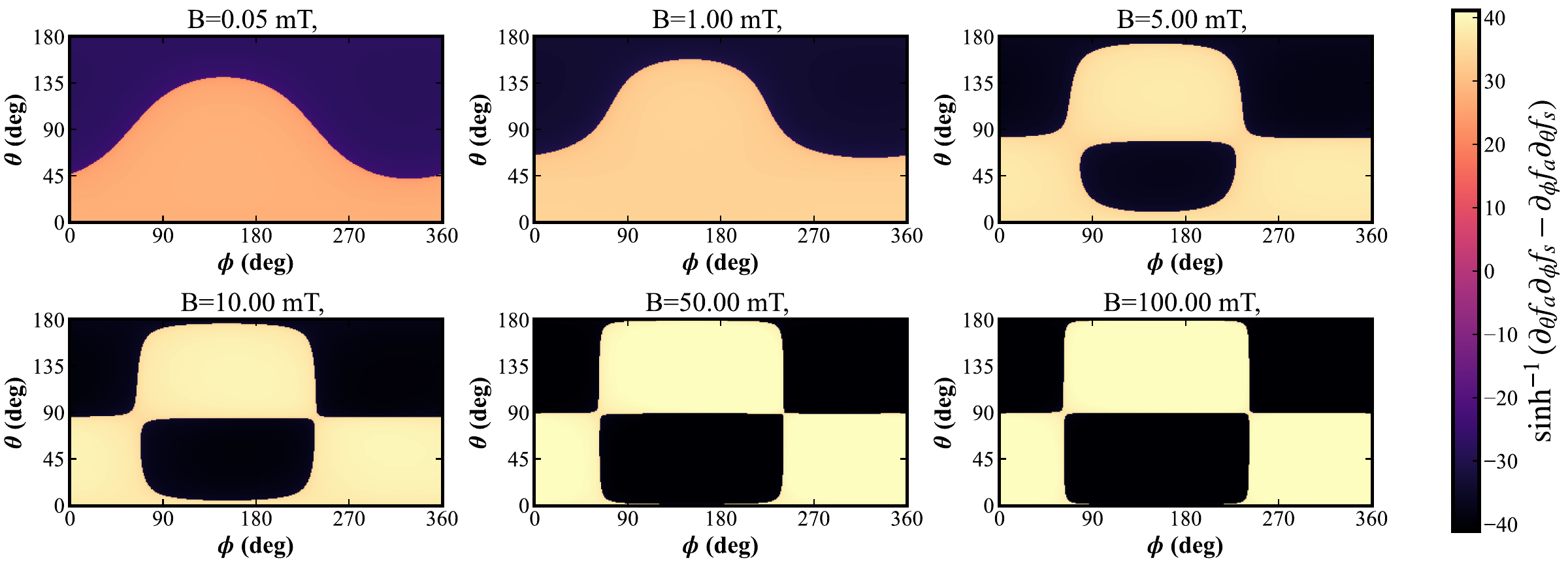}
    \caption{\label{Deadzon_fig} The quantity $\partial_\theta f_a \partial_\phi f_s - \partial_\phi f_a \partial_\theta f_s$ is plotted using the same field configuration as Fig.~4 of the main text.}
    \label{fig:placeholder}
\end{figure}

Since $\alpha_k$ are positive constants, a deadzones will occur if and only if $\partial_\theta f_a \partial_\phi f_s - \partial_\phi f_a \partial_\theta f_s = 0$. This quantity is plotted in Fig.~\ref{Deadzon_fig} for the field choices the same as in Fig.~4 of the main text. We notice that we obtain an identical deadzone profile.

In addition to the local resolution plots that appear as Fig.~4 of the main text, we can use $\zeta$ to quantify the deadzone fraction for different values of $B$-field magnitudes. Setting a threshold value of ``error area," we consider that deadzones appear whenever $\zeta$ is greater than the threshold value. The deadzone percentage over the solid angle are given in Table \ref{tab:deadzones} for various choices of threshold values with the choice of fields used in Fig.~4. We see that for any threshold value, the deadzone fraction decreases with increasing field strength.

\end{document}